\documentclass[aps,prb,twocolumn,superscriptaddress,nofootinbib]{revtex4-2}
\usepackage[utf8]{inputenc}
\usepackage{amsmath,amssymb,bm}
\usepackage{xcolor}
\usepackage{graphicx}
\usepackage[colorlinks,citecolor=blue,linkcolor=blue,urlcolor=blue]{hyperref}

\newcommand{\iu}{\mathrm{i}}
\newcommand{\tr}{\operatorname{tr}}
\newcommand{\Tr}{\operatorname{Tr}}
\newcommand{\dd}{\mathrm{d}}
\newcommand{\sH}{\mathsf{H}}
\newcommand{\sh}{\mathsf{h}}
\newcommand{\sG}{\mathsf{G}}
\newcommand{\sSig}{\mathsf{\Sigma}}
\newcommand{\Gz}{\mathsf{G}^{(0)}}
\newcommand{\sg}{\mathsf{g}}
\newcommand{\cV}{\mathcal{V}}
\newcommand{\sX}{\mathsf{X}}
\newcommand{\sS}{\mathsf{S}}
\newcommand{\sP}{\mathsf{P}}
\newcommand{\sM}{\mathsf{M}}
\newcommand{\mfr}{\mathfrak{m}}
\newcommand{\bfr}{\mathfrak{b}}
\newcommand{\gfr}{\mathfrak{g}}
\newcommand{\afr}{\mathfrak{a}}
\newcommand{\cN}{\mathcal{N}}
\newcommand{\imass}{\Lambda}
\newcommand{\cE}{\mathcal{E}}
\newcommand{\cD}{\mathcal{D}}
\newcommand{\cP}{\mathcal{P}}
\newcommand{\adj}{\operatorname{adj}}

\begin{document}

\title{A semiclassical and geometric picture for the orbital susceptibility of interacting electrons from many-body theory}
\author{Mengxing Ye}
\email[email address: ]{mengxing.ye@utah.edu}
\affiliation{Department of Physics and Astronomy, University of Utah, Salt Lake City, UT, 84112, USA}
\date{\today}

\begin{abstract}
Orbital magnetism probes both the geometry of electronic wave functions in crystals and electron correlations in narrow bands, such as those of moir\'e materials. 
Even without interactions, existing formulas give different physical readings of the susceptibility, and interactions have been treated mainly within Hartree--Fock theory. 
We derive the orbital magnetic susceptibility of interacting electrons from the Luttinger--Ward functional, using a gauge-invariant description of electrons in a uniform magnetic field. 
We consider approximations in which no closed electron path through successive interactions encloses magnetic flux, including Hartree--Fock, the self-consistent random-phase approximation and single-site dynamical mean-field theory.
The susceptibility splits into two parts: the response of the bands renormalized by the zero-field self-energy, and the magnetization produced by the field-induced self-energy. For one band per unit cell with a spin-independent self-energy, the second part vanishes, extending the Fukuyama--McClure formula to this class. For a frequency-independent self-energy and bands that do not touch, the band part is the response of a semiclassical fluid in momentum space plus Landau--Peierls diamagnetism from operator ordering. The density of states and energy of the fluid are set by the quantum geometry of the Bloch states (Berry curvature, quantum metric), the orbital moment and other interband couplings. 
These results show that, at second order in the field, the contribution of each band to the band part admits a semiclassical fluid picture, clarify the role of interactions beyond Hartree--Fock, and provide a framework for correlated multiband systems in a magnetic field.
\end{abstract}

\maketitle

\section*{Introduction}

The orbital magnetic susceptibility $\chi$ is the second-order response of the free energy to a weak magnetic field $B$. For a single band without interactions it is given by the Landau--Peierls formula, through the curvature of the band~\cite{Landau1930,Peierls1933}. For multiorbital systems, the field also deforms the Bloch states, and $\chi$ depends on their quantum geometry~\cite{QGReview2023,jiabin_2024,Gao2025quantum}, the Berry curvature and the quantum metric, together with the orbital moment and other interband couplings~\cite{Gao:2015geom,Piechon:2016geom,Huecker:2026xnw}. The susceptibility is thus a thermodynamic probe of band geometry~\cite{VallejoBustamante2021}. The observation of spontaneous orbital magnetism~\cite{Sharpe2019Emergent,Serlin2019IntrinsicQAH,Tschirhart2021,Grover2022,Redekop2024DirectMagneticImaging} and of field-induced phase transitions~\cite{Xie:2021aa,Hu:2025aa} in moir\'e materials with narrow Chern bands calls for a quantitative theory of orbital magnetism in interacting multiorbital systems, because which state wins in a field depends on $\chi$ as well as on the magnetization. While the spontaneous magnetization has been worked out in several frameworks~\cite{Ye:2026uqr,kang2026orbitalmagnetizationmagneticsusceptibility,ZhuHuang2026,Parker:2026orbHF,ChenSong2026,Liu:2026tmdorb,Vignale:2026cdft}, a theory of $\chi$ that treats band geometry and interactions on the same footing is still lacking.

Even without interactions, the theory of $\chi$ is less settled than this picture suggests. Several formulas exist for multiorbital systems: a trace formula in terms of Green's functions~\cite{GomezSantosStauber2011,raoux2014orbitalmagnetismcoupledbands}, a gauge-invariant expansion of the density of states in powers of the field~\cite{Haldane:2021fcd}, a semiclassical wave-packet theory~\cite{Gao:2015geom}, expansions in Bloch states~\cite{Blount1962,Roth:1966zzb,Ogata:2015orbital,Piechon:2016geom}, and a projector-based expansion of the density matrix of insulators~\cite{Venderbos:2026orbchi}. They largely agree on the total $\chi$ but differ by integrations by parts in momentum space, so they distribute the contribution of each band differently between the Fermi surface and the Fermi sea, and give different physical readings of the same contribution. The semiclassical picture, in which each band behaves as a fluid in phase space with a field-dependent density of states and energy, is established at first order in $B$~\cite{xiao_shi_niu_2005,Xiao_Chang_Niu_RMP}; at second order its accuracy and completeness have been questioned~\cite{Ogata:2015orbital, Park:2026moyal}. Does such a picture exist at second order, and how does it emerge from a quantum calculation of $\chi$?

Interactions add a second difficulty. The field changes not only the bands but also the self-energy, and conservation laws require the vertex corrections of the current to be consistent with the self-energy~\cite{BaymKadanoff1961,Baym1962}. The Ward identity fixes only their longitudinal part, whereas the response to a magnetic field is transverse. For one orbital per unit cell, Fukuyama and McClure solved the consistent vertex equation within the random-phase approximation and found that, at second order in the wavevector, the vertex corrections reduce to the momentum derivative of the self-energy~\cite{FukuyamaMcClure1974}; see also Ref.~\cite{MayrhoferChubukov2023}. For multiorbital systems, the field-induced change of the mean field contributes to $\chi$ in Hartree--Fock~\cite{KitaArai2005,kang2026orbitalmagnetizationmagneticsusceptibility,HuangLi2026}. Unlike an electric field, a static magnetic field does not drive the electrons out of equilibrium; it couples to their wave functions through gradients in momentum space. What, then, is the role of interactions beyond Hartree--Fock, where the self-energy can depend on frequency? General frameworks with frequency-dependent self-energies exist~\cite{KitaArai2005,Ye:2026uqr,ChenSong2026}, but how such a self-energy and its change in the field enter $\chi$, and what the resulting terms mean, have remained unclear.

In this work we compute $\chi$ from the Luttinger--Ward functional~\cite{LuttingerWard1960} in a uniform magnetic field, following Ref.~\cite{Ye:2026uqr}. Two gauge structures have to be respected. The first is the electromagnetic (EM) gauge: results must not depend on the choice of the vector potential, and this invariance underlies the consistency between the vertex corrections and the self-energy discussed above. The second is the gauge freedom of the Bloch states in momentum space, $|u_m(\bm p)\rangle\to e^{\iu\varphi_m(\bm p)}|u_m(\bm p)\rangle$, under which every band-resolved quantity must be invariant; in a field the components of the mechanical momentum no longer commute, and this freedom becomes a noncommutative gauge transformation~\cite{Douglas:2001ba,Szabo:2001kg}. We keep the EM gauge structure by writing the Green's function and the self-energy as a Wilson line times an EM-gauge-invariant function, whose Weyl symbol depends on momentum; the field then enters the Dyson equation explicitly only through the Moyal product of Weyl symbols~\cite{Ye:2026uqr}. The field is thus uniform from the outset, and there is no separation into longitudinal and transverse responses. Since $\chi$ is obtained from the thermodynamic potential specified by the functional $\Phi$ of skeleton diagrams, the vertex corrections follow from the self-energy and are consistent with it by construction. We keep the momentum-space gauge structure in two parallel ways. In the trace formula for $\chi$, we use orbital traces of the Hamiltonian renormalized by the self-energy, which make no reference to Bloch states. In the semiclassical picture, we diagonalize the bands in the field with the Moyal product and introduce a momentum that is covariant under the noncommutative gauge transformation, so that the density of states and the energy of each band are gauge-invariant functions of it. We work in the class of approximations in which no loop of $\Phi$ encloses magnetic flux, which includes Hartree--Fock, the self-consistent random-phase approximation and single-site dynamical mean-field theory~\cite{Ye:2026uqr}, and which we call \emph{no-flux approximations}.

Our main results are as follows. (i) In no-flux approximations, at finite temperature and for frequency-dependent self-energies, $\chi=\chi_{\rm band}+\chi_\Sigma$. Here $\chi_{\rm band}$ is the trace formula of Refs.~\cite{GomezSantosStauber2011,raoux2014orbitalmagnetismcoupledbands} at each Matsubara frequency, evaluated with the zero-field Hamiltonian renormalized by the self-energy, and $\chi_\Sigma$ is the orbital magnetization produced by the field-induced self-energy. Static Hartree--Fock agrees with Ref.~\cite{kang2026orbitalmagnetizationmagneticsusceptibility}. (ii) For one band per unit cell, $\chi_\Sigma$ vanishes, which extends the Fukuyama--McClure formula to all no-flux approximations, with frequency-dependent self-energies. 
(iii) For static, isolated bands, the integrated band susceptibility can be written as the response of a semiclassical fluid plus the Landau--Peierls term of each band. Matching to the trace formula gives a gauge-invariant second-order correction to the band energy.

\section*{Results}

\subsection*{A: Luttinger--Ward functional in a field and the no-flux class}

We consider electrons on a two-dimensional lattice with several orbitals per unit cell, in a uniform magnetic field $B$ perpendicular to the plane. The field enters the hopping through Peierls phases along straight lines between orbital positions, and the electrons interact through a density--density interaction. At fixed chemical potential $\mu$ and temperature $T$, the thermodynamic potential is the Luttinger--Ward functional~\cite{LuttingerWard1960},
\begin{equation}
\Omega=-T\Tr\ln\sG^{-1}-T\Tr(\sSig\circ\sG)+\Phi(\sG),\quad \frac{\delta\Phi}{\delta\sG_{12}}=T\,\sSig_{21},
\label{eq:LW}
\end{equation}
where $\Phi$ is the sum of skeleton diagrams built from the full Green's function $\sG$, and $\Omega$ is stationary with respect to $\sG$. EM gauge covariance gives every two-point function in a uniform field the form
\begin{equation}
\sG(1,2)=W_{12}\,\sG'(\bm r_1-\bm r_2,\tau_1-\tau_2),\qquad W_{12}=e^{\iu q\int_{\bm r_2}^{\bm r_1}\bm A\cdot\dd\bm r},
\label{eq:bilocal}
\end{equation}
with the Wilson line taken along the straight segment, and the same form for the self-energy $\sSig$. The function $\sG'$ is EM-gauge invariant and translation invariant. Its Fourier transform $\sG'(\bm p,\iu\omega_n)$ is the Weyl symbol of $\sG$ with respect to the mechanical momentum, below simply called the symbol, and obeys the Dyson equation~\cite{Ye:2026uqr}
\begin{equation}
\begin{gathered}
(\iu\omega_n-\sH_{\bm p,n})\star\sG'=1,\qquad \sH_{\bm p,n}=\sh_{\bm p}+\sSig'(\bm p,\iu\omega_n),\\
\star=\exp\Big(\frac{\iu\theta_{ab}}{2}\overleftarrow{\partial}_{p_a}\overrightarrow{\partial}_{p_b}\Big),\qquad \theta_{ab}=qB\epsilon_{ab},
\end{gathered}
\label{eq:Dyson}
\end{equation}
where $\sh_{\bm p}$ is the Bloch Hamiltonian, $\mu$ is absorbed into $\sH$, and $\star$ is the Moyal product. The field enters equation~\eqref{eq:Dyson} explicitly through $\theta_{ab}$ and implicitly through the self-energy, which depends on $B$. Expanding in $B$ therefore means expanding the Moyal product in momentum gradients of the symbols and the self-energy in powers of $B$,
\begin{equation}
\sSig'=\sSig^{(0)}+B\,\sSig^{(1)}+O(B^2),\qquad \sH\equiv\sh_{\bm p}+\sSig^{(0)}(\bm p,\iu\omega_n),
\label{eq:SigmaExp}
\end{equation}
where $\sSig^{(1)}$ is the field-induced self-energy and $\sH$, without indices, is the zero-field Hamiltonian renormalized by the self-energy. The expansion is controlled when the cyclotron frequency is small compared with $T$, where quantum oscillations are exponentially suppressed, and when the magnetic length is long compared with the lattice constant~\cite{Ye:2026uqr}.

\begin{figure}
\centering
\includegraphics{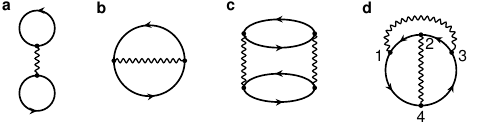}
\caption{\textbf{Skeleton diagrams of the Luttinger--Ward functional.} Lines with arrows are full Green's functions, wavy lines are the density--density interaction, and dots are interaction vertices. \textbf{a}, Hartree diagram. \textbf{b}, Fock diagram. \textbf{c}, Second-order ring diagram of the self-consistent random-phase approximation. \textbf{d}, Second-order exchange diagram. Each fermion loop in \textbf{a}--\textbf{c} satisfies the no-flux condition; the loop in \textbf{d} can enclose a finite area.}
\label{fig:diagrams}
\end{figure}

The field may also enter $\Phi$ explicitly. When each line of a fermion loop is written in the form of equation~\eqref{eq:bilocal}, the Wilson lines combine into the line integral of $\bm A$ around the polygon formed by the vertices of the loop. Hence
\begin{equation}
\Phi(\sG)=\Phi'(\sG';B),
\label{eq:PhiPrime}
\end{equation}
where $\Phi'$ consists of the same diagrams, evaluated with $\sG'$ and with a factor $e^{\iu qB\mathcal A_L}$ for each fermion loop $L$, $\mathcal A_L$ being the oriented area of its polygon~\cite{Ye:2026uqr} \textbf{(Methods 1)}. This factor is the Aharonov--Bohm phase of the loop. A loop whose vertices occupy at most two positions encloses no area, and then $\Phi'$ has no explicit dependence on $B$. This is the case in Hartree--Fock with density--density interactions between point-like orbitals (Fig.~\ref{fig:diagrams}a,b), in the self-consistent random-phase approximation, whose skeleton diagrams are rings of polarization bubbles (Fig.~\ref{fig:diagrams}c), and in single-site dynamical mean-field theory. In contrast, the loop of the second-order exchange diagram (Fig.~\ref{fig:diagrams}d) visits four positions and, for a finite-range interaction, encloses an area. We call approximations in which no loop encloses an area \emph{no-flux approximations}, and restrict to them in this paper \textbf{(Methods 1)}. Because $\partial_B\Phi'|_{\sG'}=0$, the only explicit field dependence of $\Omega$ is that of the Moyal product, in the first term of equation~\eqref{eq:LW}; the implicit dependence is through $\sG'$ and $\sSig'$. The stationarity of $\Omega$ removes $\sSig^{(1)}$ from the spontaneous magnetization, which therefore depends only on $\sH$~\cite{Ye:2026uqr}. The susceptibility, however, depends on $\sSig^{(1)}$, as we show next.

\subsection*{B: Susceptibility of interacting electrons}

We expand $\Omega$ to second order in $B$ at fixed $\mu$ and $T$, with the self-energy expanded as in equation~\eqref{eq:SigmaExp}. The stationarity of $\Omega$ removes the second-order self-energy, and the terms quadratic in $\sSig^{(1)}$ cancel \textbf{(Methods 2)}. With $\chi=-\cV^{-1}\partial_B^2\Omega|_{B=0}$, the susceptibility splits into two parts,
\begin{equation}
\chi=\chi_{\rm band}+\chi_\Sigma .
\label{eq:split}
\end{equation}

The band part, which comes solely from the $-T \Tr \ln \sG^{-1}$ term, is the trace formula of Refs.~\cite{GomezSantosStauber2011,raoux2014orbitalmagnetismcoupledbands}, evaluated at each Matsubara frequency with $\sH$ of equation~\eqref{eq:SigmaExp}:
\begin{equation}
\chi_{\rm band}=\frac{q^2\,T}{12}\sum_n\int_{\bm p}\mathcal{Z}[\sH](\iu\omega_n),
\label{eq:chiband}
\end{equation}
\begin{equation}
\begin{split}
\mathcal{Z}[\sH](E)={}&\tr[\sg\sH_{xx}\sg\sH_{yy}]-\tr[\sg\sH_{xy}\sg\sH_{xy}]\\
&-4\tr[\sg\sH_x\sg\sH_x\sg\sH_y\sg\sH_y]\\
&+4\tr[\sg\sH_x\sg\sH_y\sg\sH_x\sg\sH_y],
\end{split}
\label{eq:Z}
\end{equation}
with $\sg=(E-\sH)^{-1}$, $\sH_a=\partial_{p_a}\sH$ and $\int_{\bm p}\equiv\int\dd^2p/(2\pi)^2$. Equation~\eqref{eq:chiband} needs neither a static nor a Hermitian self-energy \textbf{(Methods 3)}. For a static self-energy the Matsubara sum gives the trace formula with Fermi functions, as used in Hartree--Fock~\cite{kang2026orbitalmagnetizationmagneticsusceptibility}. 

The second part is
\begin{equation}
\begin{gathered}
\chi_\Sigma=-T\sum_n\int_{\bm p}\tr\big[\sG^{(1)}_\theta\,\sSig^{(1)}\big],\\
\sG^{(1)}_\theta=\frac{\iu q}2\,\epsilon_{ab}\,\Gz\sH_a\Gz\sH_b\Gz,\qquad \Gz=(\iu\omega_n-\sH)^{-1},
\end{gathered}
\label{eq:chiSigma}
\end{equation}
where $\Gz$ is the zero-field Green's function and $\sG^{(1)}_\theta$ is its change at first order in $B$ at fixed self-energy, produced by the Moyal product; its antisymmetric combination $\epsilon_{ab}\sH_a\cdots\sH_b$ has the structure of the orbital moment and the Berry curvature. Equation~\eqref{eq:chiSigma} has a direct reading. The magnetization does not depend on $\sSig^{(1)}$, only on $\sH$~\cite{Ye:2026uqr}, so we write it as a functional $M[\sH]$. Then
\begin{equation}
M\big[\sH+B\,\sSig^{(1)}\big]=M[\sH]+B\,\chi_\Sigma+O(B^2):
\label{eq:Mreading}
\end{equation}
$\chi_\Sigma$ is the orbital magnetization produced by the field-induced self-energy \textbf{(Methods 4)}. The field changes the self-energy, and the changed self-energy carries a magnetization of its own. 

We emphasize that the result of this section holds in any no-flux approximation, even with a frequency-dependent self-energy. 
In static Hartree--Fock, where $\sSig^{(1)}$ is the derivative of the Hartree--Fock potential with respect to $B$, equations~\eqref{eq:split}--\eqref{eq:Mreading} agree with the result of Ref.~\cite{kang2026orbitalmagnetizationmagneticsusceptibility}.

Next, we apply this general result to two cases: (i) one band per unit cell, where $\chi_\Sigma$ vanishes and $\chi_{\rm band}$ follows directly from the trace formula; and (ii) a static self-energy with bands that do not touch, where $\chi_{\rm band}$ can be resolved into bands and interpreted as a semiclassical fluid. %

\subsection*{C: One band per unit cell}

For one band per unit cell and a self-energy that does not depend on spin, all symbols are numbers, times the identity in spin. Then $\epsilon_{ab}\sH_a\sH_b=0$, so the change of the Green's function at fixed zero-field self-energy vanishes, $\sG^{(1)}_\theta=0$, and $\chi_\Sigma$ of equation~\eqref{eq:chiSigma} vanishes accordingly. In the trace formula the two terms with four velocities cancel, so that $\chi=\chi_{\rm LP}$, where per spin
\begin{equation}
\begin{gathered}
\chi_{\rm LP}=\frac{q^2}{12}\,T\sum_n\int_{\bm p}G^2\,\big[\partial_{p_x}^2H\,\partial_{p_y}^2H-(\partial_{p_x}\partial_{p_y}H)^2\big],\\
G=(\iu\omega_n-H)^{-1},\qquad H=\varepsilon_{\bm p}+\Sigma^{(0)}(\bm p,\iu\omega_n).
\end{gathered}
\label{eq:onecomp}
\end{equation}
For a static self-energy, $T\sum_nG^2=f'$, and equation~\eqref{eq:onecomp} is the Landau--Peierls formula for the renormalized dispersion. Equation~\eqref{eq:onecomp} is the generalized Landau--Peierls formula of Fukuyama and McClure~\cite{FukuyamaMcClure1974}. They derived it for the electron gas in the random-phase approximation, with a field at small wavevector and the vertex consistent with the self-energy. Here it holds for every no-flux approximation, with a frequency-dependent self-energy, in a uniform field. In this case, vertex corrections enter only through the momentum derivative of the self-energy, which enters equation~\eqref{eq:onecomp} through the curvature of $H$.

\begin{figure}
\centering
\includegraphics[width=\linewidth]{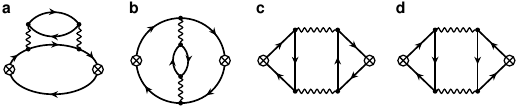}
\caption{\textbf{Diagrams of the susceptibility from the second-order ring diagram.} Lines with arrows are Green's functions, wavy lines are the interaction, and crossed circles are field vertices; diamagnetic vertices are not shown. \textbf{a}, Self-energy diagram. \textbf{b}, Maki--Thompson diagram. \textbf{c},\textbf{d}, Aslamazov--Larkin diagrams.}
\label{fig:chidiagrams}
\end{figure}

To see which diagrams contribute, consider the second-order ring diagram of the random-phase approximation (Fig.~\ref{fig:diagrams}c). Removing one Green's function gives the self-energy. The Wilson lines of the two Green's functions in the other fermion loop cancel, so the momentum derivatives of the self-energy in equation~\eqref{eq:onecomp} act only on the remaining Green's function of the same loop. To this order, equation~\eqref{eq:onecomp} therefore contains the self-energy and Maki--Thompson diagrams (Fig.~\ref{fig:chidiagrams}a,b). The Aslamazov--Larkin diagrams (Fig.~\ref{fig:chidiagrams}c,d), with one field vertex on each loop, enter only $\chi_\Sigma$. 
In terms of the gauge-invariant functions, the field vertex on a loop replaces one of its Green's functions by its first-order change $\sG^{(1)}_\theta$. Each Aslamazov--Larkin diagram then contains $\sG^{(1)}_\theta$ twice, once in each loop, and vanishes for one band. In terms of the full Green's functions, the field also acts on the Wilson lines, and the two Aslamazov--Larkin diagrams do not vanish separately but cancel each other, as found in Ref.~\cite{MayrhoferChubukov2023}.

For a local self-energy $\Sigma^{(0)}(\iu\omega_n)$, as in single-site dynamical mean-field theory, the curvature of $H$ is that of $\varepsilon_{\bm p}$, and equation~\eqref{eq:onecomp} becomes
\begin{equation}
\begin{gathered}
\chi_{\rm LP}=\frac{q^2}{12}\int_{\bm p}n'(\varepsilon_{\bm p})\,\det\big(\partial_{p_a}\partial_{p_b}\varepsilon_{\bm p}\big),\\
n(\varepsilon)=T\sum_ne^{\iu\omega_n0^+}\big[\iu\omega_n-\varepsilon-\Sigma^{(0)}(\iu\omega_n)\big]^{-1}:
\end{gathered}
\label{eq:chiDMFT}
\end{equation}
the Landau--Peierls formula with the momentum distribution of the interacting electrons, $n(\varepsilon_{\bm p})$, in place of the Fermi function. In a Fermi liquid, the jump $Z$ of $n$ at the Fermi surface gives $Z$ times the Landau--Peierls term with the bare curvature, and the incoherent part of $n$ adds a contribution from states away from the Fermi surface~\cite{LifshitzPitaevskii1980}. For a parabolic band in two dimensions, $\chi_{\rm LP}=n_{\bm p=0}\,\chi_{\rm L}$, with $\chi_{\rm L}$ Landau's diamagnetism: the susceptibility is set by the occupation of the bottom of the band.

These statements hold within the no-flux class. Beyond it, fermion loops that enclose an area add terms of second order in the field even for one band, for example the second-order exchange diagram with a finite-range interaction \textbf{(Methods 1)}.

\subsection*{D: Semiclassical fluid and quantum geometry}

We now study the physical meaning of $\chi_{\rm band}$ in multiorbital systems. Results B expanded the trace-log directly, with the matrix symbol $\sH$, which gives the trace formula. The trace formula is a powerful tool for calculating the susceptibility of a system, but it can be difficult to interpret physically. Noting that equation~\eqref{eq:chiband} is obtained from the trace-log term of equation~\eqref{eq:LW} with the self-energy at its zero-field value, for Hermitian $\sH$, one can alternatively first diagonalize $\sG^{-1}$, and thus $\sH$, band by band with the Moyal product, and then expand. Each band is then a Moyal operator with a scalar symbol, the problem of Results C, with the eigenvalues dressed by $B$ through Moyal diagonalization. We assume from here on a static self-energy, so that $\sH$ is Hermitian with band energies $\lambda_m(\bm p)$. To Moyal-diagonalize the bands perturbatively, we require that the bands be non-degenerate at every momentum. Comparing the two treatments, with the gauge freedom of the Bloch states treated properly, we find that the susceptibility $\chi_m$ of each band, which the trace formula defines uniquely, is the response of a semiclassical fluid with a gauge-invariant density of states and energy, plus the Landau--Peierls diamagnetism of the band. 

\emph{Frequency-dependent self-energy.} A causal self-energy that depends on frequency makes $\sH_{\bm p,n}$ non-Hermitian. The trace formula still holds \textbf{(Methods 3)}, but resolving it into bands requires non-Hermitian band quantities, which we do not pursue here.

\subsubsection*{D.1. Band diagonalization and the semiclassical fluid}

\begin{figure}
\centering
\includegraphics[width=\linewidth]{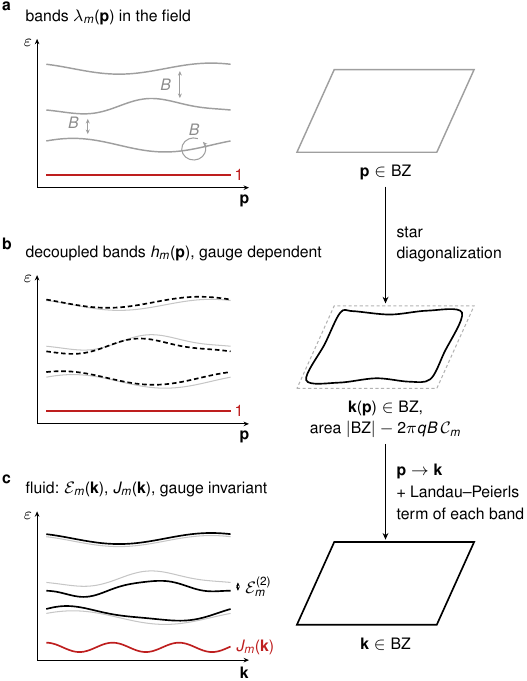}
\caption{\textbf{Band diagonalization and the semiclassical fluid (schematic).} \textbf{a}, Bands $\lambda_m(\bm p)$ of the renormalized Hamiltonian. The field acts within each band (circle) and couples different bands (vertical arrows). In the mechanical momentum $\bm p$ the density of states is uniform (red) over the Brillouin zone (BZ). \textbf{b}, After diagonalization with the Moyal product, the bands are decoupled and the field acts only within each band. Each band has a scalar symbol $h_m(\bm p)$ (dashed), which depends on the gauge of the dressed Bloch state. The measure in $\bm p$ is still uniform, but for a band with Chern number $\mathcal C_m$ the momentum runs over the region $\bm k(\bm p)\in{\rm BZ}$, whose area differs from that of the BZ by $2\pi qB\,\mathcal C_m$ (Methods 6). \textbf{c}, In the covariant momentum $\bm k$, the band is a fluid over the BZ with gauge-invariant energy $\cE_m(\bm k)$ and density of states $J_m(\bm k)$ (red), equations~\eqref{eq:fluid} and \eqref{eq:Jeps}; the Landau--Peierls term of each band stays outside the fluid. Gray lines in \textbf{b} and \textbf{c} repeat the bands of \textbf{a}. The band-resolved trace formula gives the contribution $\chi_m$ of each band uniquely, equation~\eqref{eq:chim}, and matching it with the fluid fixes the second-order energy $\cE^{(2)}_m$, equation~\eqref{eq:E2}.}
\label{fig:fluid}
\end{figure}

With the Moyal product, $\sH$ is diagonalized as~\cite{Ye:2024pty}
\begin{equation}
\sH\star|\tilde u_m\rangle=|\tilde u_m\rangle\star h_m,\qquad \langle\tilde u_m|\star|\tilde u_{m'}\rangle=\delta_{mm'},
\label{eq:stardiag}
\end{equation}
where $|\tilde u_m\rangle$ is the Bloch state dressed by the field and $h_m(\bm p)=\lambda_m+O(B)$ is a scalar, the band symbol. To apply it to the trace-log, we write the trace-log as a path integral over fermions with the action $\sum_n\int_{\bm p}\bar\psi\star(-\iu\omega_n+\sH)\star\psi$~\cite{Ye:2026uqr}. The change of variables $\psi=\sum_m|\tilde u_m\rangle\star c_m$ decouples the bands (Fig.~\ref{fig:fluid}a,b), with the action $\sum_n\int_{\bm p}\bar c_m\star(-\iu\omega_n+h_m)\star c_m$ for band $m$ \textbf{(Methods 6)}. Each band is then the problem of Results C, with the scalar symbol $h_m$. To second order in $B$, the trace-log gives the grand potential per unit area
\begin{equation}
\Xi=\sum_m\Big[\int_{\bm p}F_T(h_m)-\frac{(qB)^2}{24}\int_{\bm p}\det\imass_m\,f'(\lambda_m)\Big],
\label{eq:Xiband}
\end{equation}
with $F_T(\varepsilon)=-T\ln(1+e^{-\varepsilon/T})$, energies measured from $\mu$, $f=F_T'$, and the inverse-mass tensor $\imass_m=(\partial_a\partial_b\lambda_m)$. The first term is the grand potential of a gas of electrons with the energy $h_m(\bm p)$. The second is $-\frac12\chi_{\rm LP} B^2$ with $\chi_{\rm LP}$ of equation~\eqref{eq:onecomp} for the band $\lambda_m$. It is a form of the Wigner--Kirkwood correction~\cite{Wigner:1932eb,Kirkwood:1933cn}, which appears when the trace of a function of an operator is replaced by a phase-space integral. It exists only because the components of the mechanical momentum $\bm p$ of equation~\eqref{eq:Dyson} do not commute in a field, $[p_x,p_y]_\star=\iu qB$.

\emph{Covariant momentum and the fluid.} The band symbol $h_m(\bm p)$ is not gauge invariant. The dressed state is fixed only up to a phase, $|\tilde u_m\rangle\to|\tilde u_m\rangle\star\Theta$ with $\Theta^\dagger\star\Theta=1$, under which $h_m\to\Theta^\dagger\star h_m\star\Theta$, a gauge transformation of noncommutative gauge theory. The momentum $\bm p$ does not change under it. We therefore introduce a momentum that transforms in the same way as $h_m$, the covariant coordinate of noncommutative gauge theory~\cite{Douglas:2001ba,Szabo:2001kg,Susskind:2001fb},
\begin{equation}
k_a=p_a+qB\,\epsilon_{ab}\mathcal A_b,\qquad \mathcal A_a=\iu\langle\tilde u_m|\star|\partial_a\tilde u_m\rangle,
\label{eq:kcov}
\end{equation}
where $\mathcal A$ is the Berry connection of the dressed state. Written as a function of $\bm k$, the energy is a gauge-invariant function $\cE_m(\bm k)$, with $h_m(\bm p)=\cE_m(\bm k(\bm p))$, and so is the density of states, the Jacobian $J_m=\det(\partial\bm p/\partial\bm k)$ \textbf{(Methods 6)}. Changing variables in equation~\eqref{eq:Xiband} gives
\begin{equation}
\Xi=\sum_m\Big[\int_{\bm k}J_m\,F_T(\cE_m)-\frac{(qB)^2}{24}\int_{\bm k}\det\imass_m\,f'(\lambda_m)\Big],
\label{eq:fluid}
\end{equation}
where $\bm k$ runs over the Brillouin zone, with $\int_{\bm k}\equiv\int\dd^2k/(2\pi)^2$. Correspondingly, $\bm p$ in equation~\eqref{eq:Xiband} runs not over the Brillouin zone but over the set of $\bm p$ for which $\bm k(\bm p)$ lies in it (Fig.~\ref{fig:fluid}b, \textbf{Methods 6.3}). This region depends on the gauge, and for a band with Chern number $\mathcal C_m$ its area differs from that of the Brillouin zone by $2\pi qB\,\mathcal C_m$. The first term is a semiclassical fluid (Fig.~\ref{fig:fluid}c): each band is a gas of electrons in momentum space, with density of states $J_m$, energy $\cE_m$ and occupation $f(\cE_m)$. The second term, the Landau--Peierls term, is not part of the fluid. To first order in $B$ the fluid is established: $J_m=1-qB\,\bfr_m$ and $\cE_m=\lambda_m+qB\,\mfr_m$, with the Berry curvature $\bfr_m$ and the orbital moment $\mfr_m$ of band $m$~\cite{Chang:1995ebu,Sundaram:1999zz,xiao_shi_niu_2005,Xiao_Chang_Niu_RMP} \textbf{(Methods 5)}, and the magnetization follows~\cite{Ye:2026uqr}. At second order its completeness has been questioned~\cite{Ogata:2015orbital,Park:2026moyal}. Here it holds by construction, thanks to the gauge covariance of $h_m$ and $\bm k$.

\emph{Density of states and energy.} With the covariant momentum of equation~\eqref{eq:kcov}, to second order in $B$ \textbf{(Methods 6)},
\begin{equation}
\begin{gathered}
J_m=1-qB\,\bfr_m+(qB)^2\,\nabla\times\bm s_m,\\
\cE_m=\lambda_m+qB\,\mfr_m+(qB)^2\,\cE^{(2)}_m ,
\end{gathered}
\label{eq:Jeps}
\end{equation}
where $\bfr_m$ and $\mfr_m$ are given by equation~\eqref{eq:M-bq}, and $-qB\,\bm s_m$, given by equation~\eqref{eq:M-A1}, is the field-induced shift of the position of the electron~\cite{Gao:2014shift}. The density of states needs the dressed state only to first order, whereas the second-order energy $\cE^{(2)}_m$ needs $h_m$ to second order. We obtain $\cE^{(2)}_m$ instead from the trace formula, which we now split into unique contributions of the individual bands.

\subsubsection*{D.2. Band-resolved susceptibility from the trace formula}

Equations~\eqref{eq:chiband} and \eqref{eq:Z} contain the renormalized Hamiltonian only through traces of its resolvent and its momentum derivatives. With $\sH=\sum_m\lambda_m\sP_m$, they therefore depend only on the band energies $\lambda_m$ and the band projectors $\sP_m$, which do not change when the phases of the Bloch states are changed~\cite{Mitscherling:2024uxz}. Since $\mathcal Z(E)$ has poles only at the band energies, at most of third order, its expansion in partial fractions, $\mathcal Z(E)=12\sum_m\sum_{k=1}^3z_{m,k}/(E-\lambda_m)^k$, splits $\chi_{\rm band}$ uniquely into contributions of the bands, $\chi_{\rm band}=\sum_m\chi_m$. The coefficients $z_{m,k}$ are gauge-invariant band quantities \textbf{(Methods 7)}. The Matsubara sum turns a pole of order $k$ into the $(k-1)$th derivative of the Fermi function $f$ at the band energy, so that
\begin{equation}
\chi_m=q^2\int_{\bm p}\Big[z_{m,1}f(\lambda_m)+z_{m,2}f'(\lambda_m)+\frac12z_{m,3}f''(\lambda_m)\Big].
\label{eq:chimz}
\end{equation}
The derivatives of $f$ are confined to the Fermi surface, whereas $f$ weights the whole Fermi sea. The known formulas for $\chi$~\cite{raoux2014orbitalmagnetismcoupledbands,Gao:2015geom,Ogata:2015orbital,Piechon:2016geom} differ by total momentum derivatives, which move weight between the Fermi surface and the Fermi sea of a band but do not change the integrated $\chi_m$. 

\emph{Fermi surface and Fermi sea.} The split of equation~\eqref{eq:chimz} between the Fermi surface and the Fermi sea is therefore not unique. With $z_{m,3}$ and $z_{m,2}$ of equation~\eqref{eq:M-z32} inserted, an integration by parts within the band turns the $f''$ term into $f'$ terms, and a second one moves the velocity terms of the $f'$ coefficient into the Fermi sea, which leaves two thermal weights \textbf{(Methods 7)},
\begin{equation}
\begin{split}
\chi_m=q^2\int_{\bm p}\Big\{&\Big[\frac1{12}\det\imass_m-\mfr_m^2\Big]f'(\lambda_m)\\
&+\big(z_{m,1}-\nabla\cdot\bm\eta_m\big)f(\lambda_m)\Big\},
\end{split}
\label{eq:chim}
\end{equation}
where $\bm\eta_m$ is a vector of band quantities. The Fermi-surface part has a direct meaning. Its first term is the Landau--Peierls formula with the curvature of the band~\cite{Landau1930,Peierls1933}, which for a single band is the whole susceptibility (Results C); the second is the Curie-like response of the orbital moment. The Fermi-sea coefficient is a combination of interband couplings, and its meaning is not so evident from the trace formula alone.

\subsubsection*{D.3. Second-order energy}

We now match the fluid of equation~\eqref{eq:fluid} to the band-resolved susceptibility of equation~\eqref{eq:chim} to obtain the second-order energy $\cE^{(2)}_m$. Expanding equation~\eqref{eq:fluid} to second order in $B$, with the positional-shift term of $J_m$ integrated by parts, gives for band $m$
\begin{equation}
\begin{split}
\chi_m=q^2\int_{\bm k}\Big\{&\Big[\frac1{12}\det\imass_m-\mfr_m^2\Big]f'(\lambda_m)\\
&+2\big[\mfr_m\bfr_m-\bm s_m\cdot(\epsilon\bm v_m)-\cE^{(2)}_m\big]f(\lambda_m)\Big\}.
\end{split}
\label{eq:chifluid}
\end{equation}
Its Fermi-surface part is that of equation~\eqref{eq:chim}: the Curie term comes from the square of the first-order energy, and the Landau--Peierls term from the Moyal product. In the Fermi sea, $\mfr_m\bfr_m$ is the product of the first-order density of states and energy, and $\bm s_m\cdot(\epsilon\bm v_m)$ comes from the positional shift in $J_m$. With $z_{m,1}$ of equation~\eqref{eq:M-z1} inserted and rewritten as in equation~\eqref{eq:Cm}, comparing the Fermi-sea parts of equations~\eqref{eq:chifluid} and \eqref{eq:chim} gives the second-order energy \textbf{(Methods 8)},
\begin{equation}
\begin{split}
\cE^{(2)}_m={}&\sum_{l\neq m}\frac{\tr\big[\tilde\sM^{lm\dagger}\tilde\sM^{lm}\big]}{\lambda_m-\lambda_l}+\frac14\mfr_m\bfr_m-\frac14\cD(\imass_m,\gfr_m)\\
&+\frac18\ell_m-\bm s_m\cdot(\epsilon\bm v_m)+\frac12\nabla\cdot\cP_m ,
\end{split}
\label{eq:E2}
\end{equation}
with the velocity $\bm v_m=\nabla\lambda_m$ and the quantum metric $\gfr_m$ of equation~\eqref{eq:M-bq} \textbf{(Methods 5)}. Each term is a gauge-invariant band quantity. The first is a Van Vleck energy of virtual transitions to the other bands, with transition moments $\tilde\sM^{lm}$ (equation~\eqref{eq:M-moments}); its contribution to $\chi_m$ is paramagnetic for the lowest band. The second couples the orbital moment to the Berry curvature. The third couples the band curvature to the quantum metric through $\cD(\imass_m,\gfr_m)=\frac12[\tr\imass_m\tr\gfr_m-\tr(\imass_m\gfr_m)]$; its contribution is paramagnetic for a positive-definite $\imass_m$, since $\gfr_m$ is positive semidefinite \textbf{(Methods 5)}. The fourth, $\ell_m$ of equation~\eqref{eq:M-brackets3}, contains the curvature of $\sH$ between interband positions; for $\partial_a\partial_b\sH=\delta_{ab}/m_e$ it gives $-q^2\tr\gfr_m\,f/(4m_e)$ in $\chi_m$, the Langevin diamagnetism of an atom with the spread of the orbital replaced by the quantum metric. The fifth term is the energy of the shifted position, which cancels against the correction to the density of states in $\Xi$. The last term is the energy polarization $\cP_m$ (equation~\eqref{eq:M-xiP}), which integrates to zero over a filled band and contributes only in a metal.

\emph{Choice of momentum and wave packets.} The fluid form is not unique pointwise. Another covariant momentum, $\tilde{\bm k}=\bm k+(qB)^2\epsilon\nabla\phi$ with a periodic function $\phi$, maps the BZ onto itself and preserves area to this order. It therefore leaves $\Xi$ and $J_m$ unchanged to this order, but changes $\cE^{(2)}_m$ by $(\epsilon\bm v_m)\cdot\nabla\phi$, so gauge-invariant band energies are a choice, as noted in Ref.~\cite{Park:2026moyal}. The comparison with the trace formula fixes only the average of $\cE^{(2)}_m$ over each constant-energy contour, which is what enters thermodynamics, and hence determines $\cE^{(2)}_m$ only up to such terms. Equation~\eqref{eq:E2} is thus the second-order energy in a covariant momentum $\tilde{\bm k}$ of this form; whether $\phi=0$, so that it is the energy in $\bm k$ of equation~\eqref{eq:kcov}, requires $h_m$ to second order, which we do not compute here. With this choice, $J_m$ and $\cE_m$ are, term by term, those of the wave packet of Gao, Yang and Niu~\cite{Gao:2015geom}, except for the energy polarization, which enters $\cE^{(2)}_m$ with half the coefficient of their wave-packet energy (Supplementary Note~1). 
This discrepancy was pointed out in earlier comparisons, which were restricted to time-reversal-symmetric systems~\cite{Ogata:2015orbital,Piechon:2016geom}; with the coefficient corrected, the wave-packet result agrees with $\chi_m$ band by band, also when time-reversal symmetry is broken. Park \emph{et al.} found no change of variables that brings the band-diagonal distribution to a fluid form at second order~\cite{Park:2026moyal}; in equilibrium in a uniform field, the covariant momentum provides one.

\subsubsection*{D.4. Example: a narrow band of the Lieb lattice}

\begin{figure*}
\centering
\includegraphics[width=\textwidth]{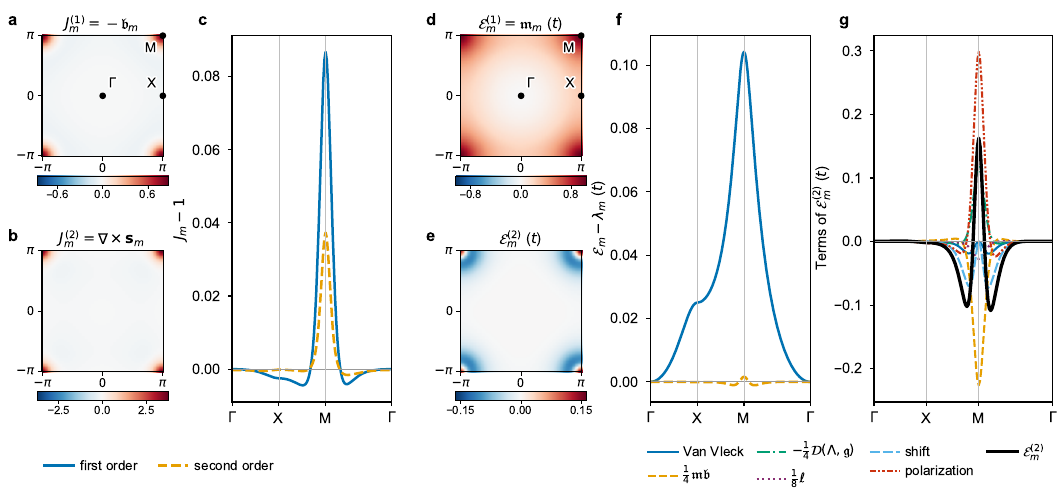}
\caption{\textbf{Semiclassical fluid of a narrow band.} Middle band of the Lieb-lattice model of Methods~9, with $\lambda=0.25t$ and $\Delta=0.2t$; Chern number zero; energies in units of $t$, momenta in units of $1/a$, $\hbar=1$. \textbf{a},\textbf{b}, First- and second-order coefficients of the density of states, $J_m=1+qB\,J^{(1)}_m+(qB)^2J^{(2)}_m$, equation~\eqref{eq:Jeps}, over the Brillouin zone $k_x,k_y\in[-\pi,\pi]$, with $\Gamma=(0,0)$, X$\,=(\pi,0)$ and M$\,=(\pi,\pi)$ marked in \textbf{a}. \textbf{c}, The two corrections along $\Gamma$--X--M--$\Gamma$ at $qB=0.1$, about $0.016$ flux quanta per unit cell: first order (solid) and second order (dashed). \textbf{d},\textbf{e}, First- and second-order coefficients of the energy, $\cE_m=\lambda_m+qB\,\cE^{(1)}_m+(qB)^2\cE^{(2)}_m$. \textbf{f}, The two corrections along the path at $qB=0.1$. \textbf{g}, Terms of $\cE^{(2)}_m$, equation~\eqref{eq:E2}: Van Vleck, orbital moment--Berry curvature, band curvature--quantum metric, Langevin, positional shift and energy polarization, and their sum.}
\label{fig:lieb}
\end{figure*}

Figure~\ref{fig:lieb} shows the density of states and the energy of the fluid for the narrow middle band of a three-band model on the Lieb lattice \textbf{(Methods 9)}. The middle band has width $0.2t$ and Chern number zero. Its minimum direct gaps to the lower and upper bands are $1.2t$ and $0.8t$, respectively, both at $M$. The corrections are largest near the corner $M$ of the Brillouin zone, where the gaps are smallest. At first order, the Berry curvature changes sign over the zone (Fig.~\ref{fig:lieb}a,c), so that the field redistributes the states of the band without changing their number, and the first-order energy $qB\,\mfr_m$ is nonnegative everywhere. At second order and $qBa^2/\hbar=0.1$, the correction to the density of states from the positional shift is a sizable fraction of the first-order Berry-curvature correction, whereas the correction to the energy is small. The second-order energy has a peak at $M$ and negative lobes around it (Fig.~\ref{fig:lieb}e,g). At $M$, the energy polarization and the orbital moment--Berry curvature term are the largest but largely cancel, and the band curvature--quantum metric term contributes comparably to the peak. The lobes come mainly from the energy of the shifted position, which vanishes at $M$, where $\bm v_m=0$. The Van Vleck and Langevin terms are small in this model.

\section*{Discussion}

{The key goal of this work was to understand how interactions and the geometry of the bands enter the orbital susceptibility together, and whether the semiclassical picture of orbital magnetism survives at second order in the field. We addressed it with the Luttinger--Ward functional written in gauge-invariant Weyl symbols, in which the field enters only through the Moyal product and through the Aharonov--Bohm phases of the fermion loops of the $\Phi$-functional. In no-flux approximations the latter is absent, and the susceptibility splits into the response of the bands renormalized by the zero-field self-energy and the magnetization produced by the field-induced self-energy. The split holds for frequency-dependent self-energies. The vertex corrections need not be constructed explicitly: they enter through the momentum dependence of the zero-field self-energy and through the field-induced self-energy, both of which follow from the same $\Phi$-functional. In static Hartree--Fock the split agrees with Ref.~\cite{kang2026orbitalmagnetizationmagneticsusceptibility}. For one band per unit cell with a spin-independent self-energy, the second part vanishes, and the interactions enter $\chi$ only through the self-energy at zero field, as in the Fukuyama--McClure formula.}

{For a static self-energy and bands that do not touch, we showed that the contribution of each band to $\chi_{\rm band}$ admits a semiclassical fluid picture at second order in the field, which follows from a quantum calculation. Diagonalizing the bands with the Moyal product turns each band into a gas of electrons in momentum space, whose density of states and energy are gauge-invariant functions of a covariant momentum. The Landau--Peierls term of each band comes from operator ordering and stays outside the fluid. The trace formula, split into bands, fixes the contribution of each band uniquely, and matching the fluid to it gives the second-order energy as a local, gauge-invariant band quantity, up to the choice of the covariant momentum. }

{We emphasize the role of the two momenta in this picture. The mechanical momentum $\bm p$ has a uniform density of states, but after the band diagonalization the region it runs over depends on the gauge of the dressed Bloch state, and for a band with Chern number $\mathcal C_m$ its area differs from that of the Brillouin zone by $2\pi qB\,\mathcal C_m$. The covariant momentum $\bm k$ runs over the Brillouin zone, and the Berry curvature enters instead through the density of states $J_m$. Both count the same states. Keeping track of the region of integration is therefore essential for Chern bands, which are central to orbital magnetism in moir\'e materials.}

{The fluid form rests on a static self-energy and on bands that do not touch, whereas the split of $\chi$ and the trace formula do not. The framework is not tied to a particular no-flux approximation, and it opens several directions. One is the orbital response of electrons whose self-energy depends strongly on frequency, for one-band as well as for multiband systems. The trace formula then holds at each Matsubara frequency, but the band quantities depend on frequency, and how the geometry of the bands shows up in the susceptibility of such correlated electrons is an open question. Another is interactions beyond the no-flux class, where closed electron paths enclose magnetic flux and the $\Phi$-functional depends on the field explicitly. Such terms appear already at second order in a finite-range interaction, and they enter the other thermodynamic responses to the field as well. We expect these questions to be most relevant to narrow bands with strong interactions and nontrivial quantum geometry, such as those of moir\'e materials, and leave them to future work.}

\section*{Methods}

\subsection*{1. Luttinger--Ward functional in symbols and the no-flux condition}

Here we write each term of the functional of equation~\eqref{eq:LW} in terms of the symbols $\sG'$, $\sSig'$ and $\sH_{\bm p,n}$, following Ref.~\cite{Ye:2026uqr}. The field then enters in two ways: implicitly, through the symbols, and explicitly, through the Moyal product in the first term and through flux factors in $\Phi$. For a function $\mathsf X(\bm p,\iu\omega_n)$ we write $\langle\mathsf X\rangle\equiv T\sum_n\int_{\bm p}\tr\mathsf X$, and we split $\Omega=\Omega^{(a)}+\Omega^{(b)}$ with $\Omega^{(a)}=-T\Tr\ln\sG^{-1}$ and $\Omega^{(b)}=-T\Tr(\sSig\circ\sG)+\Phi(\sG)$.

Momentum derivatives act on the symbols in the convention in which the orbital positions enter the Bloch phases, $\sh_{\bm p}=\sum_{\bm\delta}(-\mathsf t_{\bm\delta})\,e^{-\iu\bm p\cdot\bm\delta}$ with $\bm\delta$ the bond vector between orbital positions, as straight-line Peierls phases require~\cite{Ye:2026uqr}. The symbols are then not periodic in the Brillouin zone. For a reciprocal lattice vector $\bm G$, $\sh_{\bm p+\bm G}=\mathsf U^\dagger\sh_{\bm p}\mathsf U$ with $\mathsf U=\mathrm{diag}(e^{\iu\bm G\cdot\bm d_\alpha})$ and $\bm d_\alpha$ the position of orbital $\alpha$ in the cell~\cite{Chen:2011md}, and $\sSig'$ and $\sG'$ transform in the same way. Traces of products of symbols and their momentum derivatives are therefore periodic, which is all that the integrations by parts in $\bm p$ below require.

The first part is the trace-log of a Moyal operator,
\begin{equation}
\begin{gathered}
\Omega^{(a)}=-T\sum_n\Tr\ln\big[\beta(-\iu\omega_n+\hat\sH_n)\big],\\
(\hat\sH_n\psi)(\bm p)=(\sH_{\bm p,n}\star\psi)(\bm p),
\end{gathered}
\label{eq:M-Omegaa}
\end{equation}
where $\hat\sH_n$ acts on momentum-space wave functions $\psi(\bm p)$ by Moyal multiplication with the symbol $\sH_{\bm p,n}$ of equation~\eqref{eq:Dyson}, and $\beta=1/T$. 

In the second part, the Wilson lines of $\sSig(1,2)$ and $\sG(2,1)$ run along the same segment in opposite directions and cancel, $W_{12}W_{21}=1$, so that $-T\Tr(\sSig\circ\sG)=-\cV\langle\sSig'\sG'\rangle$, an ordinary product of symbols without explicit field dependence. The functional $\Phi$ is a sum of skeleton diagrams, each made of closed fermion loops joined by interaction lines. For density--density interactions the bare vertices carry no Wilson lines, and for a loop $L$ with vertices $1,\dots,k$ equation~\eqref{eq:bilocal} gives
\begin{equation}
\sG(1,2)\,\sG(2,3)\cdots\sG(k,1)=e^{\iu qB\mathcal A_L}\,\sG'_{12}\,\sG'_{23}\cdots\sG'_{k1},
\label{eq:M-loop}
\end{equation}
with $\sG'_{ij}\equiv\sG'(\bm r_i-\bm r_j,\tau_i-\tau_j)$. Here $qB\mathcal A_L$ is $q$ times the line integral of $\bm A$ around the closed polygon $\bm r_1\to\bm r_k\to\cdots\to\bm r_2\to\bm r_1$ traced by the straight Wilson lines, and by Stokes' theorem $\mathcal A_L$ is its oriented area. This gives equation~\eqref{eq:PhiPrime}: $\Phi'$ depends on $B$ implicitly, through $\sG'$, and explicitly, through the flux factors. Altogether,
\begin{equation}
\Omega^{(b)}=-\cV\,\langle\sSig'\sG'\rangle+\Phi'(\sG';B).
\label{eq:M-Omegab}
\end{equation}
We now differentiate $\Omega^{(b)}$ with respect to $B$ at fixed $\mu$ and $T$. A change $\delta\sG'$ at fixed $B$ changes $\sG$ by $W_{12}\,\delta\sG'$ with the same Wilson lines, so by equation~\eqref{eq:LW} it changes $\Phi'$ by $T\Tr(\sSig\circ\delta\sG)=\cV\langle\sSig'\,\delta\sG'\rangle$, the Wilson lines cancelling as in the trace term. This change cancels against $-\cV\langle\sSig'\,\partial_B\sG'\rangle$ from the trace term, and
\begin{equation}
\frac{\dd\Omega^{(b)}}{\dd B}=-\cV\,\big\langle\partial_B\sSig'\,\sG'\big\rangle+\partial_B\Phi'\big|_{\sG'} .
\label{eq:M-dOmegab}
\end{equation}
The last term is the derivative of the flux factors at fixed $\sG'$. It is the same sum of diagrams as $\Phi'$, with each diagram multiplied by $\iu q\mathcal A_L$, where $L$ is the fermion loop of the diagram.

A no-flux approximation is one in which every fermion loop has zero area, so that $\Phi'$ does not depend on $B$ explicitly, $\partial_B\Phi'|_{\sG'}=0$. In the Hartree diagram each loop closes at a single point. In the Fock diagram, $\sSig(1,2)=-V(1-2)\sG(1,2)$, the loop has two vertices. In the self-consistent random-phase approximation, $\Phi$ is a sum of rings of bubbles $\sG(3,4)\sG(4,3)$, with two vertices each. In single-site dynamical mean-field theory with the orbitals of a site at one position, $\Phi$ depends only on the local $\sG(\bm r,\bm r)$, for which the Wilson line is unity. 

The term does not vanish in general when a loop encloses an area. For example, the second-order exchange diagram of Fig.~\ref{fig:diagrams}d, with the vertices numbered as in the figure, is $V(1-3)V(2-4)\tr[\sG(1,2)\sG(2,3)\sG(3,4)\sG(4,1)]$. Its loop has $\mathcal A_L=-\frac12[(\bm r_1-\bm r_3)\times(\bm r_2-\bm r_4)]_z$, which is nonzero for a finite-range interaction. We note in passing that symmetry constraints can cancel the contributions of different loops to $\partial_B\Phi'|_{\sG'}$. For example, at $B=0$, where this term would contribute to the spontaneous magnetization, it vanishes in a time-reversal-symmetric state and, by the combined $C_2T$ symmetry, for systems with one orbital per unit cell without spin--orbit coupling.

\subsection*{2. Expansion to second order in the field}

Here we derive equations~\eqref{eq:split}--\eqref{eq:chiSigma}. We write $\Omega=\sum_kB^k\Omega_k$, so that $\chi=-2\Omega_2/\cV$, and keep the second-order self-energy, $\sSig'=\sSig^{(0)}+B\sSig^{(1)}+B^2\sSig^{(2)}+O(B^3)$. We expand the two parts of the functional, $\Omega^{(a)}$ and $\Omega^{(b)}$, separately and then add them.

\textbf{\emph{Expansion of $\Omega^{(a)}$.}} The first part, equation~\eqref{eq:M-Omegaa}, depends on the field explicitly through the Moyal product and implicitly through $\sSig'$. We expand it in three steps: the Moyal operator, the logarithm, and the trace.

First, the Moyal operator. It is convenient to work with first-quantized operators, denoted by a wide hat on a function, $\widehat{\mathsf F}$: it multiplies a momentum-space wave function $\psi(\bm p)$ by $\mathsf F(\bm p)$. A narrow hat, as in $\hat\sH_n$ of equation~\eqref{eq:M-Omegaa}, denotes instead the operator that acts by Moyal multiplication with a symbol. The position operator in this representation is $\widehat{\sX}_b=\iu\partial_{p_b}$, and $[\widehat{\sX}_a,\widehat{\mathsf F}]=\iu\,\widehat{\partial_{p_a}\mathsf F}$. With $\partial_{p_b}\psi=-\iu\widehat{\sX}_b\psi$ and $\partial_{p_a}\mathsf F=-\iu[\widehat{\sX}_a,\widehat{\mathsf F}]$, the Moyal product of equation~\eqref{eq:Dyson} becomes~\cite{Ye:2026uqr}
\begin{multline}
\mathsf F\star\psi=\Big(\widehat{\mathsf F}+\sum_{m\ge1}\frac1{m!}\Big(\prod_{i=1}^{m}\frac{-\iu\theta_{a_ib_i}}2\Big)\\
\times\big[\widehat{\sX}_{a_m},\big[\cdots,\big[\widehat{\sX}_{a_1},\widehat{\mathsf F}\big]\big]\big]\,\widehat{\sX}_{b_1}\cdots\widehat{\sX}_{b_m}\Big)\psi .
\label{eq:M-moyalX}
\end{multline}

Applying equation~\eqref{eq:M-moyalX} to $\sH_{\bm p,n}=\sH+B\sSig^{(1)}+B^2\sSig^{(2)}+O(B^3)$, with $\theta_{ab}=qB\epsilon_{ab}$,
\begin{equation}
\hat\sH_n=\widehat{\sH}+B\widehat{\mathsf V}_1+B^2\widehat{\mathsf V}_2+O(B^3),
\label{eq:M-Hexp}
\end{equation}
\begin{equation}
\begin{gathered}
\widehat{\mathsf V}_1=\widehat{\sSig}^{(1)}+\frac q2\epsilon_{ab}\widehat{\sH}_a\widehat{\sX}_b,\\
\widehat{\mathsf V}_2=\widehat{\sSig}^{(2)}+\frac q2\epsilon_{ab}\widehat{\sSig}^{(1)}_a\widehat{\sX}_b+\frac{q^2}8\epsilon_{ab}\epsilon_{cd}\widehat{\sH}_{ac}\widehat{\sX}_b\widehat{\sX}_d ,
\end{gathered}
\label{eq:M-V12}
\end{equation}
with $\sSig^{(1)}_a=\partial_{p_a}\sSig^{(1)}$ and $\sH_{ac}=\partial_{p_a}\partial_{p_c}\sH$. The terms without the self-energy have a simple meaning. With the velocity $\widehat{v}_a=\widehat{\sH}_a$, the orbital term of $\widehat{\mathsf V}_1$ is $\frac q2\epsilon_{ab}\widehat{\sH}_a\widehat{\sX}_b=-\frac q2(\widehat{\bm\sX}\times\widehat{\bm v})_z$: the coupling $-Bm_z$ of the orbital moment $\bm m=\frac q2\,\bm r\times\bm v$. The last term of $\widehat{\mathsf V}_2$ is the diamagnetic term; for a parabolic band, $\sH_{ac}=\delta_{ac}/m^*$, it is $q^2|\widehat{\bm\sX}|^2/(8m^*)$, the familiar $q^2A^2/(2m^*)$. We note that this analogy is only qualitative. Normal orderings and open derivatives are technically important in the calculation. Also, for Bloch electrons the velocity and the inverse-mass tensor are matrices in orbital space, so both couplings also connect different bands. The other terms contain the field-induced self-energy: $\sSig^{(1)}$ and $\sSig^{(2)}$ themselves, and, in $\widehat{\mathsf V}_2$, the orbital coupling acting on $\sSig^{(1)}$.

Second, the logarithm. The zero-field operator does not commute with $\widehat{\mathsf V}_1$ and $\widehat{\mathsf V}_2$. We therefore use $\ln\hat{\mathsf O}=\int_0^\infty\dd z\,[(1+z)^{-1}-(\hat{\mathsf O}+z)^{-1}]$~\cite{Ye:2026uqr} and expand the resolvent. With $z=\beta\zeta$, the zero-field resolvent is the multiplication operator $\widehat{\sg}$ by $\sg(E)=(E-\sH)^{-1}$ at the complex energy $E=\iu\omega_n-\zeta$, and
\begin{equation}
\Omega^{(a)}_2=-T\sum_n\Tr\int_0^\infty\dd\zeta\,\Big[\widehat{\sg}\widehat{\mathsf V}_2\widehat{\sg}+\widehat{\sg}\widehat{\mathsf V}_1\widehat{\sg}\widehat{\mathsf V}_1\widehat{\sg}\Big].
\label{eq:M-Omegaa2op}
\end{equation}

Third, the trace in equation~\eqref{eq:M-Omegaa2op}. It runs over the wave functions $\psi(\bm p)$, contains the open derivative operator $\widehat{\sX}$, and is not cyclic across $\widehat{\sX}$. For example, $\Tr[\widehat{\mathsf F}\widehat{\sX}_b\widehat{\mathsf G}]-\Tr[\widehat{\mathsf G}\widehat{\mathsf F}\widehat{\sX}_b]=\iu\cV\int_{\bm p}\tr[\mathsf F\,\partial_{p_b}\mathsf G]$, which is nonzero in general. 
We therefore keep the order of the operators and bring each product to normal order. Using $[\widehat{\sX}_a,\widehat{\mathsf F}]=\iu\,\widehat{\partial_{p_a}\mathsf F}$ repeatedly, we move every $\widehat{\sX}$ to the right end. The product then takes the form $\widehat{\mathsf F}^{(0)}+\widehat{\mathsf F}^{(1)}_b\widehat{\sX}_b+\widehat{\mathsf F}^{(2)}_{bd}\widehat{\sX}_b\widehat{\sX}_d$, where the $\widehat{\sX}$-free part $\mathsf F^{(0)}$ is obtained by letting each $\widehat{\sX}_b$ act as $\iu\partial_{p_b}$ on everything to its right in the original product. The trace of each term follows from the momentum basis, $\langle\bm p|\bm p'\rangle=(2\pi)^2\delta(\bm p-\bm p')$:
\begin{equation}
\begin{gathered}
\Tr\big[\widehat{\mathsf F}\widehat{\sX}_{b_1}\cdots\widehat{\sX}_{b_k}\big]=c_{b_1\cdots b_k}\int_{\bm p}\tr\mathsf F,\\
c_{b_1\cdots b_k}=\Big[\iu\partial_{p_{b_1}}\cdots\iu\partial_{p_{b_k}}(2\pi)^2\delta(\bm p-\bm p')\Big]_{\bm p'=\bm p}.
\end{gathered}
\label{eq:M-traces}
\end{equation}
For $k=0$, $c=(2\pi)^2\delta(\bm 0)=\cV$ is the area of the system. For $k=1$, $c_b=0$ because the derivative of the $\delta$ function is odd. For $k=2$, $c_{bd}$ is a momentum-independent constant that diverges with the system size. Hence
\begin{equation}
\Tr\big[\widehat{\mathsf F}^{(0)}+\widehat{\mathsf F}^{(1)}_b\widehat{\sX}_b+\widehat{\mathsf F}^{(2)}_{bd}\widehat{\sX}_b\widehat{\sX}_d\big]=\cV\int_{\bm p}\tr\mathsf F^{(0)}+c_{bd}\int_{\bm p}\tr\mathsf F^{(2)}_{bd}.
\label{eq:M-tracenormal}
\end{equation}
The last term vanishes. Only the band terms of equation~\eqref{eq:M-Omegaa2op} contain two position operators: the diamagnetic term of $\widehat{\mathsf V}_2$ and the two orbital couplings in $\widehat{\mathsf V}_1\widehat{\mathsf V}_1$. Contracted with the symmetric $c_{bd}$, their coefficients combine into
\begin{equation}
\mathsf F^{(2)}_{bd}=\frac{q^2}8\,\epsilon_{ab}\epsilon_{cd}\,\partial_{p_a}\partial_{p_c}\sg.
\label{eq:M-F2}
\end{equation}
While $\sg$ is not periodic in the Brillouin zone, $\tr \sg$ remains periodic, and thus the momentum integral of a total derivative of $\tr\sg$ vanishes for any value of $c_{bd}$. Only $\mathsf F^{(0)}$ survives. 
After this step all traces are ordinary matrix traces at fixed $\bm p$, and cyclic permutations are allowed.

The terms of equation~\eqref{eq:M-Omegaa2op} fall into a band part and self-energy terms. The band part consists of the terms without the self-energy, $\widehat{\sH}_{ac}\widehat{\sX}_b\widehat{\sX}_d$ from $\widehat{\mathsf V}_2$ and two orbital couplings from $\widehat{\mathsf V}_1\widehat{\mathsf V}_1$. They give $\Omega^{(a)}_{2,\rm band}=-\cV\chi_{\rm band}/2$ with
\begin{equation}
\begin{gathered}
\chi_{\rm band}=q^2\,T\sum_n\int_{\bm p}\int_0^\infty\dd\zeta\;\mathcal Y(\iu\omega_n-\zeta),\\
\begin{aligned}\mathcal Y(E)=-\epsilon_{ab}\epsilon_{cd}\Big\{&\frac14\tr\big[\sg\sH_{ac}\,\partial_b\partial_d\sg\big]\\
&+\frac12\tr\big[\sg\sH_a\,\partial_b(\sg\sH_c\,\partial_d\sg)\big]\Big\},\end{aligned}
\end{gathered}
\label{eq:M-Y}
\end{equation}
where $\partial_b=\partial_{p_b}$ and $\partial_b\sg=\sg\sH_b\sg$. This is the non-interacting expression with $\sh_{\bm p}$ replaced by $\sH$ at each Matsubara frequency. Methods~3 brings it to the form of equation~\eqref{eq:chiband}.

The self-energy terms, the remaining terms of equation~\eqref{eq:M-Omegaa2op}, have at most one $\widehat{\sX}$. After normal ordering, $\Omega^{(a)}_{2,\Sigma}=-\cV\,T\sum_n\int_{\bm p}\int_0^\infty\dd\zeta\,[\varphi_1+\varphi_2+\frac{\iu q}2\varphi_3]$, where
\begin{equation}
\begin{gathered}
\varphi_1=\tr\big[\sg\sSig^{(2)}\sg\big],\qquad \varphi_2=\tr\big[\sg\sSig^{(1)}\sg\sSig^{(1)}\sg\big],\\
\begin{aligned}\varphi_3=\epsilon_{ab}\Big(&\tr\big[\sg\sSig^{(1)}_a\,\partial_b\sg\big]+\tr\big[\sg\sSig^{(1)}\sg\sH_a\,\partial_b\sg\big]\\
&+\tr\big[\sg\sH_a\,\partial_b(\sg\sSig^{(1)}\sg)\big]\Big).\end{aligned}
\end{gathered}
\label{eq:M-phis}
\end{equation}
Since $\partial_\zeta\sg=\sg^2$, a trace $F$ that contains $\sg$ obeys $\int_0^\infty\dd\zeta\,\partial_\zeta F(\iu\omega_n-\zeta)=-F(\iu\omega_n)$, and $\sg(\iu\omega_n)=\Gz$. The first two terms are $\zeta$ derivatives, $\varphi_1=\partial_\zeta\tr[\sg\sSig^{(2)}]$ and $\varphi_2=\frac12\partial_\zeta\tr[\sg\sSig^{(1)}\sg\sSig^{(1)}]$. The third is the first-order change of the integrand of the magnetization, $\epsilon_{ab}\tr[\sg\sH_a\,\partial_b\sg]$, under $\sH\to\sH+\sSig^{(1)}$: the three insertions $\sg\to\sg\sSig^{(1)}\sg$ and $\sH_a\to\sSig^{(1)}_a$. After the two terms with $\sSig^{(1)}_a$ are integrated by parts in $\bm p$, it becomes a $\zeta$ derivative as well,
\begin{equation}
\begin{split}
\varphi_3={}&\partial_\zeta\Big(\epsilon_{ab}\tr\big[\sSig^{(1)}\sg\sH_a\sg\sH_b\sg\big]\Big)\\
&+\epsilon_{ab}\partial_a\tr\big[\sSig^{(1)}(\sg\sH_b\sg^2-\sg^2\sH_b\sg)\big].
\end{split}
\label{eq:M-phi3}
\end{equation}
The second term is a total momentum derivative of a periodic function in the Brillouin zone, and thus vanishes upon integration. Collecting the band part and the self-energy terms, with $\sG^{(1)}_\theta$ of equation~\eqref{eq:chiSigma},
\begin{equation}
\begin{split}
\Omega^{(a)}_2={}&-\frac\cV2\,\chi_{\rm band}+\cV\big\langle\sSig^{(2)}\Gz\big\rangle\\
&+\frac\cV2\big\langle\sSig^{(1)}\Gz\sSig^{(1)}\Gz\big\rangle+\cV\big\langle\sSig^{(1)}\sG^{(1)}_\theta\big\rangle .
\end{split}
\label{eq:M-Omegaa2}
\end{equation}

\textbf{\emph{Expansion of $\Omega^{(b)}$.}} The second part needs no operator algebra. In a no-flux approximation, equation~\eqref{eq:M-dOmegab} reads $\dd\Omega^{(b)}/\dd B=-\cV\langle\partial_B\sSig'\,\sG'\rangle$. With $\partial_B\sSig'=\sSig^{(1)}+2B\sSig^{(2)}+O(B^2)$ and $\sG'=\Gz+B\sG^{(1)}+O(B^2)$, its zeroth-order coefficient is $\Omega^{(b)}_1=-\cV\langle\sSig^{(1)}\Gz\rangle$, and its coefficient of $B$ is $2\Omega^{(b)}_2$, so that $\Omega^{(b)}_2=-\cV\langle\sSig^{(2)}\Gz\rangle-\frac\cV2\langle\sSig^{(1)}\sG^{(1)}\rangle$. The Green's function at first order follows from the Dyson equation~\eqref{eq:Dyson} at $O(B)$,
\begin{equation}
\frac{\iu q}2\epsilon_{ab}\,\partial_{p_a}(\iu\omega_n-\sH)\,\partial_{p_b}\Gz+(\iu\omega_n-\sH)\,\sG^{(1)}-\sSig^{(1)}\Gz=0,
\end{equation}
where the first term is the first-order Moyal correction. Multiplying by $\Gz$ from the left,
\begin{equation}
\sG^{(1)}=\Gz\sSig^{(1)}\Gz+\sG^{(1)}_\theta ,
\label{eq:M-G1}
\end{equation}
where $\sG^{(1)}_\theta$ of equation~\eqref{eq:chiSigma} comes from the Moyal product at fixed self-energy, and $\Gz\sSig^{(1)}\Gz$ is the response to the field-induced self-energy. Hence
\begin{equation}
\begin{split}
\Omega^{(b)}_2={}&-\cV\big\langle\sSig^{(2)}\Gz\big\rangle-\frac\cV2\big\langle\sSig^{(1)}\Gz\sSig^{(1)}\Gz\big\rangle\\
&-\frac\cV2\big\langle\sSig^{(1)}\sG^{(1)}_\theta\big\rangle .
\end{split}
\label{eq:M-Omegab2}
\end{equation}

\textbf{\emph{Sum of the two parts.}} Adding equations~\eqref{eq:M-Omegaa2} and \eqref{eq:M-Omegab2} term by term, the terms with $\sSig^{(2)}$ cancel, because $\Gz$ enters $\Omega^{(a)}$ as the resolvent of $\sH$ at $\iu\omega_n$ and $\Omega^{(b)}$ as the zero-field Green's function, which agree. The terms quadratic in $\sSig^{(1)}$ cancel as well, and the cross term is left with the coefficient $1-\frac12=\frac12$:
\begin{equation}
\Omega_2=-\frac\cV2\,\chi_{\rm band}+\frac\cV2\big\langle\sSig^{(1)}\sG^{(1)}_\theta\big\rangle .
\label{eq:M-Omega2sum}
\end{equation}
With $\chi=-2\Omega_2/\cV$, this is equation~\eqref{eq:split} with $\chi_\Sigma$ of equation~\eqref{eq:chiSigma}. At first order, $\Omega^{(b)}_1$ cancels the term $\cV\langle\sSig^{(1)}\Gz\rangle$ of $\Omega^{(a)}_1$, so that $\sSig^{(1)}$ drops out of the magnetization, which depends only on $\sH$~\cite{Ye:2026uqr}.

\textbf{\emph{Assumptions.}} The derivation rests on two assumptions: a no-flux approximation, and the invertibility of $E-\sH$ on the path $E=\iu\omega_n-\zeta$, $\zeta\ge0$, which holds for a causal self-energy. The integrations by parts in $\bm p$ need only the periodicity of traces of symbols, which holds in general (see the beginning of Methods). The self-energy is assumed neither static nor Hermitian.

\subsection*{3. Trace formula at each Matsubara frequency}

Here we bring $\chi_{\rm band}$ of equation~\eqref{eq:M-Y} to the trace formula, equation~\eqref{eq:chiband}. The integrand $\mathcal Y(E)$ is a total momentum derivative plus an energy derivative. Define
\begin{equation}
\begin{split}
\mathcal X_a={}&\frac13\epsilon_{ab}\epsilon_{cd}\Big(\tr[\sg\sH_b\sg\sH_c\sg\sH_d\sg]-\tr[\sg\sH_c\sg\sH_d\sg\sH_b\sg]\Big)\\
&+\frac1{12}\epsilon_{ab}\epsilon_{cd}\Big(\tr[\sg\sH_{bc}\sg\sH_d\sg]+\tr[\sg\sH_d\sg\sH_{bc}\sg]\Big),
\end{split}
\label{eq:M-X}
\end{equation}
\begin{equation}
\mathcal Z=2\,\epsilon_{ab}\epsilon_{cd}\tr[\sg\sH_a\sg\sH_b\sg\sH_c\sg\sH_d]+\frac12\,\epsilon_{ab}\epsilon_{cd}\tr[\sg\sH_{ac}\sg\sH_{bd}] .
\label{eq:M-Z}
\end{equation}
Then, at each $\bm p$ and $E$,
\begin{equation}
\mathcal Y(E)=\partial_a\mathcal X_a(E)+\frac1{12}\,\partial_E\mathcal Z(E).
\label{eq:M-YXZ}
\end{equation}
To verify equation~\eqref{eq:M-YXZ}, one expands both sides in traces of products of $\sg$ and derivatives of $\sH$, using $\partial_a\sg=\sg\sH_a\sg$ and $\partial_E\sg=-\sg^2$, and compares them with the help of cyclicity, the relabeling of contracted indices, and the two-dimensional identity $\epsilon_{ab}\epsilon_{cd}+\epsilon_{ac}\epsilon_{db}+\epsilon_{ad}\epsilon_{bc}=0$. (See Supplementary Note 2.) For $E=\iu\omega_n-\zeta$ off the real axis, $\mathcal X_a$ is smooth and periodic in the Brillouin zone, so $\int_{\bm p}\partial_a\mathcal X_a=0$. Since $\mathcal Z=O(E^{-2})$ at large $|E|$, $\int_0^\infty\dd\zeta\,\partial_E\mathcal Z(\iu\omega_n-\zeta)=\mathcal Z(\iu\omega_n)$. This gives equation~\eqref{eq:chiband}, and writing out the contractions in equation~\eqref{eq:M-Z} gives equation~\eqref{eq:Z}.

Two remarks are in order. First, the derivation does not use Hermiticity of $\sH$, so the trace formula applies to frequency-dependent self-energies within no-flux approximations. Second, the trace formula holds after the momentum integral, at each Matsubara frequency, and the integrand in $\bm p$ is not unique: by equation~\eqref{eq:M-YXZ}, $\mathcal Y$ and the integrand of the trace formula differ by the total momentum derivative $\partial_a\mathcal X_a$, as in the gauge-invariant expansion of the density of states~\cite{Haldane:2021fcd}.

\subsection*{4. Magnetization of the field-induced self-energy}

\textbf{\emph{Reading of $\chi_\Sigma$.}} The magnetization $M=-\Omega_1/\cV$ depends only on $\sH$ (Methods 2)~\cite{Ye:2026uqr}, which defines the functional
\begin{equation}
\begin{gathered}
M[\sH]=T\sum_n\int_{\bm p}\int_0^\infty\dd\zeta\,\frac{\iu q}2\,\epsilon_{ab}\tr\big[\sg\sH_a\,\partial_b\sg\big](\iu\omega_n-\zeta),\\
\sg=(E-\sH)^{-1}.
\end{gathered}
\label{eq:M-Mfunc}
\end{equation}
The integral of $\varphi_3$ gives $\chi_\Sigma$. In equation~\eqref{eq:M-phi3}, the total momentum derivative drops out after $\int_{\bm p}$, and the $\zeta$ derivative integrates to minus its value at $\zeta=0$, where $\sg=\Gz$. With $\sG^{(1)}_\theta$ of equation~\eqref{eq:chiSigma},
\begin{equation}
\begin{split}
&T\sum_n\int_{\bm p}\int_0^\infty\dd\zeta\,\frac{\iu q}2\,\varphi_3(\iu\omega_n-\zeta)\\
&\quad=-\frac{\iu q}2\,\epsilon_{ab}\big\langle\sSig^{(1)}\Gz\sH_a\Gz\sH_b\Gz\big\rangle\\
&\quad=-\big\langle\sSig^{(1)}\sG^{(1)}_\theta\big\rangle=\chi_\Sigma .
\end{split}
\label{eq:M-phi3chi}
\end{equation}
On the other hand, $\varphi_3$ is the first-order change of the integrand of equation~\eqref{eq:M-Mfunc} under $\sH\to\sH+\sSig^{(1)}$ (see above equation~\eqref{eq:M-phi3}). The left-hand side of equation~\eqref{eq:M-phi3chi} is therefore the first-order change of the magnetization functional, $\frac{\dd}{\dd\eta}M[\sH+\eta\sSig^{(1)}]\big|_{\eta=0}$. Hence $M[\sH+B\sSig^{(1)}]=M[\sH]+B\chi_\Sigma+O(B^2)$, which is equation~\eqref{eq:Mreading}.

\subsection*{5. Band quantities and notation}

\begin{figure*}
\centering
\includegraphics{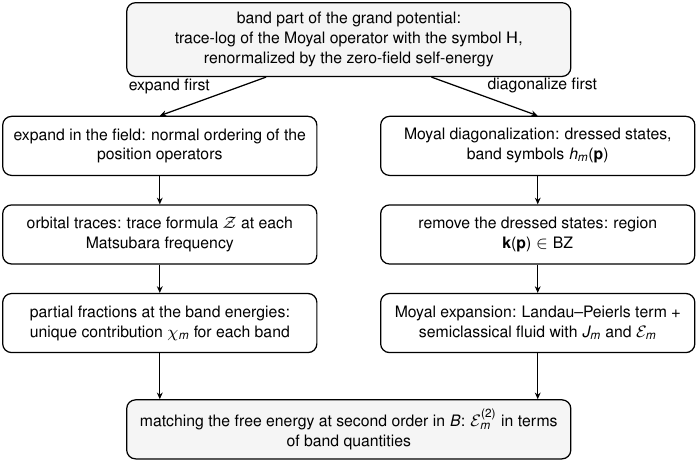}
\caption{\textbf{Derivation of Results D.} The band part of the grand potential is the trace-log of a Moyal operator (Methods 1). Expanded first, it gives the trace formula at each Matsubara frequency (Methods 2 and 3), whose partial fractions define the contribution $\chi_m$ of each band uniquely (Methods 7). Diagonalized first, it gives the semiclassical fluid with density of states $J_m$ and energy $\cE_m$, plus the Landau--Peierls term of each band (Methods 6). Matching the two free energies at second order in $B$ fixes $\cE^{(2)}_m$ (Methods 8). The band quantities used on both sides are defined in Methods 5.}
\label{fig:onetrace}
\end{figure*}

Results D is derived in Methods~5--8, which evaluate the band part of the grand potential in two ways, summarized in Fig.~\ref{fig:onetrace}: expanded first, through the trace formula, and diagonalized first, leading to the semiclassical fluid. Matching the two free energies at second order in $B$ fixes the second-order energy $\cE^{(2)}_m$ in the semiclassical interpretation. The band quantities used in both approaches are defined here.

When $\sH$ is Hermitian, it has real band energies $\lambda_l$ and orthogonal projectors $\sP_l$, $\sH=\sum_l\lambda_l\sP_l$, and we take the bands to be non-degenerate at every momentum. The resolvent $\sg(E)=(E-\sH)^{-1}=\sum_l\sP_l/(E-\lambda_l)$ then has a simple pole at each band energy. In the trace formula, quantities of band $m$ follow from the Laurent expansion of the resolvent about the pole of band $m$,
\begin{equation}
\begin{gathered}
\sg(E)=\frac{\sP_m}{E-\lambda_m}+\sum_{j\ge0}(\lambda_m-E)^j\,\sS^{j+1},\\
\sS\equiv\sum_{l\neq m}\frac{\sP_l}{\lambda_m-\lambda_l}.
\end{gathered}
\label{eq:M-gLaurent}
\end{equation}
The first term is the pole of band $m$. The other bands contribute $\sum_{l\neq m}\sP_l/(E-\lambda_l)$, which stays finite at $E=\lambda_m$; the remaining terms are its Taylor expansion in $E-\lambda_m$, and the reduced resolvent $\sS$ of band $m$ is its value at $E=\lambda_m$. At $E=\iu\omega_n$ the expansion is in powers of $\iu\omega_n-\lambda_m$. Inserting equation~\eqref{eq:M-gLaurent} into a trace of resolvents and momentum derivatives of $\sH$, such as $\mathcal Z$ of equation~\eqref{eq:Z}, and collecting the powers of $E-\lambda_m$ gives traces consisting of $\sP_m$, powers of $\sS$ and derivatives of $\sH$; the procedure and the intermediate expressions are given in Supplementary Note 3. Since $\sP_m$ has rank one, each such trace is a product of connected brackets
\begin{equation}
\langle\sX_1\sS^{j_1}\sX_2\cdots\sS^{j_{r-1}}\sX_r\rangle_m\equiv\tr\big[\sP_m\sX_1\sS^{j_1}\sX_2\cdots\sS^{j_{r-1}}\sX_r\big],
\label{eq:M-Sbracket}
\end{equation}
where each $\sX_i$ is a first or second momentum derivative of $\sH$. These brackets contain only band energies and projectors.

\textbf{\emph{Band quantities.}} We use a few band quantities, defined by such brackets. They are scalars, vectors and two-index tensors in the plane: the indices $a,b,c,d\in\{x,y\}$ are spatial, repeated indices are summed, and $\epsilon_{ab}$ is the Levi-Civita tensor with $\epsilon_{xy}=1$. We drop the band label on vectors and tensors. The simplest brackets define
\begin{equation}
\begin{gathered}
v_a=\langle\sH_a\rangle_m,\quad w_{ab}=\langle\sH_{ab}\rangle_m,\quad K_{ab}=2\,\mathrm{Re}\langle\sH_a\sS^3\sH_b\rangle_m,\\
\langle\sH_a\sS\sH_b\rangle_m=\cN_{ab}-\iu\mfr_m\epsilon_{ab},\\
\langle\sH_a\sS^2\sH_b\rangle_m=\gfr_{ab}-\frac\iu2\bfr_m\epsilon_{ab},
\end{gathered}
\label{eq:M-bq}
\end{equation}
with $\cN$, $\gfr$ and $K$ real and symmetric. Here $v_a=\partial_a\lambda_m$ is the velocity, $\gfr$ the quantum metric tensor, $\bfr_m$ the Berry curvature and $\mfr_m$ the orbital moment~\cite{Mitscherling:2024uxz}. The inverse-mass tensor of equation~\eqref{eq:fluid}, $\imass_{ab}=\partial_a\partial_b\lambda_m$, splits as $\imass=w+2\cN$ into the expectation value $w$ of the Hessian of $\sH$ and an interband part $2\cN$. Finally, $K$ is an energy-weighted metric. The moment operators and the vectors built from them are
\begin{equation}
\begin{gathered}
\sM=\frac\iu2\epsilon_{ab}\sH_a\sS\sH_b,\qquad \sM^{(2)}=\frac\iu2\epsilon_{ab}\sH_a\sS^2\sH_b,\\
\tilde\sM=\frac\iu2\epsilon_{ab}(\sH_a+v_a)\sS\sH_b,\\
\afr_a=\mathrm{Im}\langle\sM\sS^2\sH_a\rangle_m,\qquad \afr^{(1)}_a=\mathrm{Im}\langle\sM\sS\sH_a\rangle_m,\\
\afr^{(2)}_a=\mathrm{Im}\langle\sM^{(2)}\sS\sH_a\rangle_m .
\end{gathered}
\label{eq:M-moments}
\end{equation}
With $\tilde\sM^{lm}=\sP_l\tilde\sM\sP_m$, $\langle\tilde\sM^\dagger\sS\tilde\sM\rangle_m=\sum_{l\neq m}\tr[\tilde\sM^{lm\dagger}\tilde\sM^{lm}]/(\lambda_m-\lambda_l)$, the Van Vleck term of equation~\eqref{eq:E2}. Three further scalars occur, a bracket of four velocities whose contracted indices cross, and two brackets with the Hessian of $\sH$:
\begin{equation}
\begin{gathered}
\rho_m=\epsilon_{ab}\epsilon_{cd}\langle\sH_a\sS\sH_c\sS\sH_b\sS\sH_d\rangle_m,\\
\nu_m=\epsilon_{ab}\epsilon_{cd}\langle\sH_{ac}\sS\sH_{bd}\rangle_m,\qquad \ell_m=\epsilon_{ab}\epsilon_{cd}\langle\sH_b\sS\sH_{ac}\sS\sH_d\rangle_m .
\end{gathered}
\label{eq:M-brackets3}
\end{equation}
For $\partial_a\partial_b\sH=\delta_{ab}/m_e$, as for electrons with mass $m_e$ in a periodic potential, $\ell_m=\epsilon_{ab}\epsilon_{ad}\langle\sH_b\sS^2\sH_d\rangle_m/m_e=\tr\gfr/m_e$, since $\epsilon_{ab}\epsilon_{ad}=\delta_{bd}$ and the antisymmetric part of $\langle\sH_b\sS^2\sH_d\rangle_m$ is traceless.

\textbf{\emph{Two-dimensional notation.}} Contractions with two Levi-Civita tensors are written with three operations on two-index tensors $X$ and $Y$:
\begin{equation}
\begin{gathered}
\cD(X,Y)=\frac12\epsilon_{ab}\epsilon_{cd}X_{ac}Y_{bd}=\frac12\big[\tr X\tr Y-\tr(XY)\big],\\
\adj X=\epsilon^TX\epsilon,\\
\mathcal T[X]=\epsilon_{ab}\epsilon_{cd}X_{ac}v_bv_d=(\epsilon\bm v)\cdot X\cdot(\epsilon\bm v),
\end{gathered}
\label{eq:M-2d}
\end{equation}
with $(\epsilon\bm v)_a=\epsilon_{ab}v_b$. The mixed determinant $\cD$ couples two tensors as the determinant couples a tensor to itself: $\cD(X,X)=\det X$ and $\det(X+Y)=\det X+2\cD(X,Y)+\det Y$. For a symmetric $X$, $\adj X=(\tr X)\openone-X$, so that $\cD(X,Y)=\frac12\tr(X\adj Y)$; if $Y$ is positive semidefinite, so is $\adj Y$, which has the same eigenvalues, and $\cD(X,Y)\ge0$ for a positive-definite $X$. In particular, $\cD(\imass,\gfr)\ge0$ for a positive-definite inverse-mass tensor, since the quantum metric is positive semidefinite. {As a result, the curvature--metric term is paramagnetic where the occupied states lie on a convex part of the band (positive-definite $\imass$, as near a band minimum) and diamagnetic where they lie on a concave part (negative-definite $\imass$, as near a band maximum); at a saddle point its sign depends on the metric.} The vector $\epsilon\bm v$ is the velocity rotated by $\pi/2$, tangent to the line of constant $\lambda_m$, so that $\mathcal T[X]=|\bm v|^2X_{tt}$, with $X_{tt}$ the component of $X$ along the constant-energy contour. For the momentum derivatives of vectors and tensors we write
\begin{equation}
(\nabla\cdot X)_b=\partial_aX_{ab},\qquad \nabla\times\bm X=\partial_xX_y-\partial_yX_x .
\label{eq:M-nabla}
\end{equation}
{The same quantities arise in the Moyal diagonalization of Methods~6, where $\sS$ mixes the other bands into the dressed state, as in non-degenerate perturbation theory, equation~\eqref{eq:M-u1}. They therefore enter both evaluations of the trace-log (Fig.~\ref{fig:onetrace}).}

\subsection*{6. Semiclassical fluid}

Here we derive equations~\eqref{eq:Xiband}, \eqref{eq:fluid} and \eqref{eq:Jeps} for a static self-energy; equation~\eqref{eq:E2} follows in Methods~8. The momentum argument $\bm p$ of the symbols in equation~\eqref{eq:Dyson} is the mechanical momentum: $[p_a,\mathsf X]_\star=\iu qB\,\epsilon_{ab}\partial_b\mathsf X$ for any symbol $\mathsf X$, and $[p_x,p_y]_\star=\iu qB$.

\subsubsection*{6.1. Band diagonalization and the trace}

The band part of the response, $\chi_{\rm band}$ and, at first order, the magnetization, comes from $\Omega^{(a)}$ with the self-energy fixed at its zero-field value (Methods~2). For a static self-energy, $\sH$ is Hermitian and independent of $n$. Following Ref.~\cite{Ye:2026uqr}, we write equation~\eqref{eq:M-Omegaa} as a path integral over fermion fields $\psi_n(\bm p)$,
\begin{multline}
\Omega^{(a)}=-T\ln\int\mathcal D\bar\psi\,\mathcal D\psi\\
\times\exp\Big[-\sum_n\int_{\bm p}\bar\psi_n\star(-\iu\omega_n+\sH)\star\psi_n\Big].
\label{eq:M-PI}
\end{multline}
The symbol $\sH$ and the fields $\psi_n$ are periodic in $\bm p$, up to the phases of the orbital positions, and $\bm p$ runs over the Brillouin zone (BZ). The dressed states of equation~\eqref{eq:stardiag}, $|\tilde u_m\rangle=|u_m\rangle+qB\,|u_{m,1}\rangle+O(B^2)$, are orthonormal and complete under the Moyal product, $\sum_m|\tilde u_m\rangle\star\langle\tilde u_m|=1$. With $\psi_n=\sum_m|\tilde u_m\rangle\star c_{m,n}$ and $\bar\psi_n=\sum_m\bar c_{m,n}\star\langle\tilde u_m|$, equation~\eqref{eq:stardiag} and the associativity of the Moyal product give the action $\sum_{m,n}\int_{\bm p}\bar c_{m,n}\star(-\iu\omega_n+h_m)\star c_{m,n}$, which decouples the bands.

The fields $c_{m,n}$ cannot be integrated out directly, because the range of $\bm p$ is not evident for them. If the Chern number $\mathcal C_m$ of the band vanishes, $|\tilde u_m\rangle$ can be chosen periodic, and the independent modes are $c_{m,n}(\bm p)$ with $\bm p$ in the BZ. If $\mathcal C_m\neq0$, a smooth gauge on the $\bm p$ plane is not periodic, $|\tilde u_m(\bm p+\bm G)\rangle=|\tilde u_m(\bm p)\rangle\star\Theta_{\bm G}$ and $c_{m,n}(\bm p+\bm G)=\Theta_{\bm G}^\dagger\star c_{m,n}(\bm p)$. The Moyal product with $\Theta_{\bm G}$ shifts the momentum~\cite{ye-wang-1}, so that the modes with $\bm p$ in the BZ are not the independent ones. 
We therefore take the trace over $\psi$, for which the range of $\bm p$ is known. Doing the Matsubara sum with the convergence factor $e^{\iu\omega_n0^+}$ gives the grand potential as the trace of a function of the single-particle Hamiltonian~\cite{Blount1962,raoux2014orbitalmagnetismcoupledbands,Haldane:2021fcd}, $\Omega^{(a)}=\Tr F_T(\hat\sH)$. Here $\hat\sH$ is the Moyal operator with the symbol $\sH$, and $F_T(\varepsilon)=-T\ln(1+e^{-\varepsilon/T})$, with energies measured from $\mu$, is the grand potential of a single level, with $F_T'=f$ the Fermi function. We write $[F]_\star(\sH)$ and $[F]_\star(h_m)$ for the symbols of $F(\hat\sH)$ and $F(\hat h_m)$, with $\hat h_m$ the Moyal operator with the symbol $h_m$. The matrix $\mathcal U$ whose columns are the dressed states is unitary under the Moyal product, $\mathcal U^\dagger\star\mathcal U=\mathcal U\star\mathcal U^\dagger=1$, by their orthonormality and completeness, and it star-diagonalizes $\sH$, $\mathcal U^\dagger\star\sH\star\mathcal U=\mathrm{diag}(h_m)$. By associativity, $\hat\sH^k$ has the symbol $\sH\star\cdots\star\sH=\mathcal U\star\mathrm{diag}(h_m\star\cdots\star h_m)\star\mathcal U^\dagger$, so the same $\mathcal U$ star-diagonalizes every function of $\hat\sH$, $[F]_\star(\sH)=\sum_m|\tilde u_m\rangle\star[F]_\star(h_m)\star\langle\tilde u_m|$. Since the trace of a Moyal operator is $\cV$ times the Brillouin-zone integral of the trace of its symbol (Methods~2),
\begin{equation}
\Xi=\frac{\Omega^{(a)}}{\cV}=\sum_m\int_{\bm p\in{\rm BZ}}\tr\big[|\tilde u_m\rangle\star[F_T]_\star(h_m)\star\langle\tilde u_m|\big].
\label{eq:M-Xidef}
\end{equation}
After introducing the covariant momentum (Methods~6.2), we follow three steps to arrive at the semiclassical interpretation, all to second order in $B$: (i) removing the dressed states from the trace (Methods~6.3); (ii) expanding $[F_T]_\star(h_m)$, which gives equation~\eqref{eq:Xiband} (Methods~6.4); (iii) changing variables to the covariant momentum, which gives equation~\eqref{eq:fluid} (Methods~6.5).

\subsubsection*{6.2. Covariant momentum and gauge covariance}

The dressed state is fixed only up to a phase freedom of the Bloch state in the field, under which $|\tilde u_m\rangle\to|\tilde u_m\rangle\star\Theta$ with $\Theta^\dagger\star\Theta=1$. Accordingly, $h_m\to\Theta^\dagger\star h_m\star\Theta$. As a function of $\bm p$, $h_m$ is therefore not gauge invariant. At first order, $h_m(\bm p)=\lambda_m(\bm p+qB\,\epsilon\bm A)+qB\,\mfr_m+O(B^2)$, with the Berry connection $A_a=\iu\langle u_m|\partial_au_m\rangle$: the gauge dependence sits in the argument while $\lambda_m$ and $\mfr_m$ are gauge-independent functions, up to order $B$. In terms of the shifted momentum $\bm p+qB\,\epsilon\bm A$, the Jacobian is $1-qB\,\bfr_m+O(B^2)$, which is gauge invariant: it is the Berry-curvature correction to the density of states~\cite{xiao_shi_niu_2005,Ye:2024pty}.

To generalize this idea to order $B^2$, we use the covariant momentum of equation~\eqref{eq:kcov}, which, built with the Berry connection $\mathcal A$ of the dressed state, transforms as $\bm k\to\Theta^\dagger\star\bm k\star\Theta$ at all orders in $B$, because the inhomogeneous term $\iu\Theta^\dagger\star\partial_a\Theta$ of $\mathcal A$ cancels the commutator $[p_a,\Theta]_\star$. This is the covariant coordinate of noncommutative gauge theory~\cite{Douglas:2001ba,Szabo:2001kg,Susskind:2001fb}. Hence $h_m(\bm p)=\cE_m(\bm k(\bm p))$. Because the gauge transformation acts alike on $h_m$ and on $\bm k$, the function $\cE_m(\bm k)$ must be the same in every gauge. The Jacobian $J_m=\det(\partial\bm p/\partial\bm k)$ obeys $1/J_m=[k_x,k_y]_\star/(\iu qB)+O(B^4)$. Because $[k_x,k_y]_\star$ is gauge covariant, the functional form of $J_m(\bm k)$ must be gauge invariant for the same reason. Both are local: at each order in $B$ the Moyal product involves finitely many momentum derivatives at the same point, so $h_m$, $\mathcal A$ and $\bm k$, and hence $\cE_m(\bm k)$ and $J_m(\bm k)$, are local functions of the Bloch Hamiltonian. 

\subsubsection*{6.3. Removing the dressed states: region of integration}

With the normalization $\langle\tilde u_m|\star|\tilde u_m\rangle=1$, any scalar symbol $X$ obeys
\begin{equation}
\tr\big[|\tilde u_m\rangle\star X\star\langle\tilde u_m|\big]=X-qB\,\epsilon_{ab}\,\partial_a(A_bX)+O(B^2),
\label{eq:M-remove}
\end{equation}
with the Berry connection $A_a$ of Methods~6.2. The left side is gauge invariant and periodic, whereas $X$ and the total derivative separately are not. The total derivative integrates to a boundary term, which moves the boundary of the BZ by $-qB\,\epsilon_{ab}A_b$. At first order this shift can be absorbed into a change of variable $\bm p\to\bm k(\bm p)=\bm p+qB\,\epsilon\bm A$, which is the covariant momentum of equation~\eqref{eq:kcov}. 
\begin{equation}
\int_{\bm p\in{\rm BZ}}\tr\big[|\tilde u_m\rangle\star X\star\langle\tilde u_m|\big]=\int_{\bm k(\bm p)\in{\rm BZ}}X .
\label{eq:M-region}
\end{equation}
The region on the right, the set of $\bm p$ that $\bm k (\bm p)$ maps into the BZ, depends on the band. Its area is smaller than that of the BZ by $2\pi qB\mathcal C_m$, which reproduces the Berry-curvature correction to the number of states of the band~\cite{xiao_shi_niu_2005}. For $\mathcal C_m=0$ and a periodic gauge, opposite edges move together, and the region can be replaced by the BZ. Earlier treatments take the trace directly in the band representation, which amounts to replacing the left side of equation~\eqref{eq:M-remove} by $X$ with $\bm p$ in the BZ~\cite{Blount1962}. This holds for $\mathcal C_m=0$; for $\mathcal C_m\neq0$ the dressed states must be kept, because they fix the region of integration. At higher order in $B$, we conjecture that equation~\eqref{eq:M-region} holds with $\bm k(\bm p)$ the covariant momentum of equation~\eqref{eq:kcov}. This is a sufficient condition to ensure gauge invariance of the integral. As $X$ is gauge covariant, the integral on the right side is gauge invariant when the integration region in terms of the gauge-covariant coordinate $\bm k$ is gauge invariant. The most natural choice is to take the region of $\bm k$ to be the BZ. In the following, we assume this conjecture holds at order $B^2$. This assumption does not affect the results and their interpretation: $J_m$ follows from the gauge-covariant momentum $\bm k$ alone (Methods~6.2), and $\cE^{(2)}_m$ is obtained by matching the fluid, with $\bm k$ over the BZ, to the trace formula for $\chi_m$ (Methods~8), so that the fluid reproduces $\chi_m$ by construction. Only the identification of this $\cE^{(2)}_m$ with the second-order term of the band symbol, $h_m(\bm p)=\cE_m(\bm k(\bm p))$, relies on it.

\subsubsection*{6.4. Landau--Peierls term and the fluid}

Taking $X$ in equation~\eqref{eq:M-region} as $[F_T]_\star(h_m)$, what remains for each band is the problem of Results~C, with the scalar symbol $h_m$. The field enters through $h_m$ and through the Moyal product. At fixed symbol, the Moyal product gives no first-order term for a scalar, because it is antisymmetric in the two momentum derivatives. Its second-order term can therefore be evaluated with $\lambda_m$, which is periodic, and it is $-\frac12\chi_{\rm LP}B^2$ with $\chi_{\rm LP}$ of equation~\eqref{eq:onecomp} for the band $\lambda_m$:
\begin{equation}
\begin{split}
\int_{\bm p}[F_T]_\star(h_m)={}&\int_{\bm p}F_T(h_m)\\
&-\frac{(qB)^2}{24}\int_{\bm p}\det\imass_m\,f'(\lambda_m)+O(B^3).
\end{split}
\label{eq:M-WK}
\end{equation}
Summed over bands, this is equation~\eqref{eq:Xiband}: once decoupled, each band carries the Landau--Peierls diamagnetism of its own dispersion.

Changing variables from $\bm p$ to $\bm k$ in equation~\eqref{eq:Xiband} gives equation~\eqref{eq:fluid}, where $\bm k$ runs over the BZ by equation~\eqref{eq:M-region}. The fluid form therefore holds by construction; its content lies in $J_m$ and $\cE_m$.

\subsubsection*{6.5. Density of states and energy}

We now derive $J_m$ and $\cE_m$ to second order in $B$. To obtain $J_m$, we need the gauge field $\mathcal A$ to order $B$. The same first-order state gives $\cE_m$ to first order. With $J_m$ to second order and $\cE_m$ to first order, we then obtain $\cE_m$ to second order in $B$ by matching the second-order term of equation~\eqref{eq:fluid} with $\chi_m$ of equation~\eqref{eq:chim} (Methods~8). In this way, the ambiguity of the integration region in terms of $\bm k$ at order $B^2$ does not affect the results and their interpretation (Methods~6.3). A direct derivation of $\cE^{(2)}_m$ from the band symbol $h_m$ at second order, and its comparison with the matching, are left to future work, in connection with the coadjoint-orbit bosonization of multiorbital systems~\cite{Ye:2024pty}.

\textbf{\emph{Gauge field and density of states.}} At $O(B)$ the band diagonalization gives
\begin{equation}
|u_{m,1}\rangle=\Big(-\frac{\bfr_m}4+\iu\alpha\Big)|u_m\rangle+\sS\tilde\sM|u_m\rangle+\frac12(\epsilon\bm A)_a\,\sS\sH_a|u_m\rangle,
\label{eq:M-u1}
\end{equation}
with $\alpha$ a free real function, the phase freedom at this order, and the reduced resolvent $\sS$ and the moment operator $\tilde\sM$ of Methods~5. 
The Berry connection of the dressed state is $\mathcal A=\bm A+qB\,\mathcal A^{(1)}+O(B^2)$, with
\begin{equation}
\begin{gathered}
\mathcal A^{(1)}=-\bm s_m-\nabla\alpha+\frac12\bfr_m\bm A+\frac12\big((\epsilon\bm A)\cdot\nabla\big)\bm A,\\
\bm s_m=2\afr+\frac12K\epsilon\bm v-\bm\gamma,\qquad \gamma_a=\frac12\epsilon_{ij}\partial_i\gfr_{aj} .
\end{gathered}
\label{eq:M-A1}
\end{equation}
Here $\afr$, $K$ and $\gfr$ are the band quantities of equations~\eqref{eq:M-bq} and \eqref{eq:M-moments} (Methods~5). Inserting $\mathcal A$ in $\det(\partial\bm k/\partial\bm p)=1/J_m$ and writing the result as a function of $\bm k$ gives $J_m$ of equation~\eqref{eq:Jeps}. Of the terms of $\mathcal A^{(1)}$, only $-\bm s_m$ survives: the gradient has no curl, and the terms with $\bm A$ drop out together with the change of argument from $\bm p$ to $\bm k$. Since the Berry connection is the position of a Bloch electron within the unit cell~\cite{Blount1962}, we interpret $-qB\,\bm s_m$ as the shift of this position induced by the field. Its first part comes from the interband mixing, and $\bm\gamma$, which contains the Christoffel symbols of the quantum metric, from the first-order Moyal term in $\mathcal A$. 
With $h_m(\bm p)=\cE_m(\bm k(\bm p))$ and the first-order band symbol of Methods~6.2, $\cE_m=\lambda_m+qB\,\mfr_m+O(B^2)$. At first order, equation~\eqref{eq:fluid} then gives $qB\sum_m\int_{\bm k}[\mfr_mf-\bfr_mF_T]$, and minus its field derivative, $M=-q\sum_m\int_{\bm k}[\mfr_mf-\bfr_mF_T]$, has the standard form of the spontaneous orbital magnetization~\cite{Thonhauser2005,xiao_shi_niu_2005}.

\textbf{\emph{Fluid at second order.}} With $J_m$ and $\cE^{(1)}_m=\mfr_m$ known, the only unknown in the second-order term of equation~\eqref{eq:fluid} is $\cE^{(2)}_m$, which we obtain by comparing this term with $\chi_m$ in Methods~8. Write $\Xi=\Xi_0+qB\,\Xi_1+(qB)^2\Xi_2$, so that $\chi=-2q^2\Xi_2$, and drop the band label where no confusion arises. Expanding equation~\eqref{eq:fluid} with $J_m$ and $\cE_m$ of equation~\eqref{eq:Jeps}, $F_T(\cE_m)=F_T(\lambda_m)+qB\,\mfr_mf+(qB)^2[\cE^{(2)}_mf+\frac12\mfr_m^2f']+O(B^3)$, gives
\begin{equation}
\begin{split}
\Xi_2=\int_{\bm k}\Big[&\cE^{(2)}_mf+\frac12\mfr_m^2f'-\mfr_m\bfr_mf\\
&+(\nabla\times\bm s_m)F_T-\frac1{24}\det\imass\,f'\Big],
\end{split}
\label{eq:M-Xi2}
\end{equation}
where $-\mfr_m\bfr_mf$ is the product of the first-order density of states and energy, and the last term is the Landau--Peierls term.

\subsection*{7. Band-resolved form}

With the band energies and projectors of Methods~5, the resolvent is $\sg(E)=\sum_l\sP_l/(E-\lambda_l)$, so that at fixed $\bm p$ and $n$, $\mathcal Z(E)$ of equation~\eqref{eq:Z} is a rational function of $E$ with poles only at the band energies.

\textbf{\emph{Partial fractions.}} A trace with $r$ resolvents has poles of order at most $r$, and the fourth-order poles of the traces with four resolvents cancel after antisymmetrization. The poles of $\mathcal Z$ are therefore at most of third order. At large $|E|$ each resolvent is $O(E^{-1})$, and every term of $\mathcal Z$ contains at least two of them, so that $\mathcal Z=O(E^{-2})$. A rational function that vanishes at infinity equals the sum of its principal parts at its poles, and their coefficients are unique. With a factor $12$ for convenience,
\begin{equation}
\begin{gathered}
\mathcal Z(E)=12\sum_m\sum_{k=1}^3\frac{z_{m,k}}{(E-\lambda_m)^k},\\
z_{m,k}=\frac1{12}\oint_{\lambda_m}\frac{\dd E}{2\pi\iu}\,(E-\lambda_m)^{k-1}\mathcal Z(E).
\end{gathered}
\label{eq:M-Zpf}
\end{equation}
At large $|E|$ the right-hand side is $12\sum_mz_{m,1}/E+O(E^{-2})$, so that $\mathcal Z=O(E^{-2})$ requires $\sum_mz_{m,1}=0$. At $E=\iu\omega_n$, $(E-\lambda_m)^{-k}=\mathcal G_{m,n}^k$, and equation~\eqref{eq:chiband} becomes $\chi_{\rm band}=\sum_m\chi_m$ with
\begin{equation}
\chi_m=q^2\,T\sum_n\int_{\bm p}\big[z_{m,1}\mathcal G_{m,n}+z_{m,2}\mathcal G_{m,n}^2+z_{m,3}\mathcal G_{m,n}^3\big].
\label{eq:M-chimG}
\end{equation}
The terms with $\mathcal G_{m,n}^2$ and $\mathcal G_{m,n}^3$ decay as $\omega_n^{-2}$ or faster, and their Matsubara sums converge absolutely. The term $z_{m,1}\mathcal G_{m,n}$ decays only as $\omega_n^{-1}$; its sum converges only with the convergence factor $e^{\iu\omega_n0^+}$ of the thermodynamic potential, which gives $T\sum_ne^{\iu\omega_n0^+}\mathcal G_{m,n}=f(\lambda_m)$ for a static band. Since $\sum_mz_{m,1}=0$, these tails cancel in the sum over bands, so that $\chi_{\rm band}$ itself converges absolutely and does not depend on the convergence factor. For a single band, the factor $e^{\iu\omega_n0^+}$ fixes the convention that an empty band does not contribute; the opposite factor $e^{-\iu\omega_n0^+}$ would replace $f(\lambda_m)$ by $f(\lambda_m)-1$ and shift $\chi_m$ by the constant $-q^2\int_{\bm p}z_{m,1}$, which does not depend on $\mu$. This choice of convention should not affect the physical results, even band-resolved measurements of $\chi_m$. For example, the $\mu$-dependence of $\chi_m$, which sets the second-order phase of the quantum oscillations of band $m$~\cite{Huecker:2026xnw}, is unique in any convention. 

For a static self-energy, $T\sum_n\mathcal G_{m,n}^k=f^{(k-1)}(\lambda_m)/(k-1)!$, which gives equation~\eqref{eq:chimz}.

\textbf{\emph{Laurent coefficients.}} Because the coefficients are unique, $z_{m,k}$ can be computed one band at a time: inserting the Laurent expansion of equation~\eqref{eq:M-gLaurent} into equation~\eqref{eq:Z} and collecting the coefficients of $(E-\lambda_m)^{-k}$ expresses $z_{m,k}$ through the band quantities of Methods~5 (Supplementary Note 3):
\begin{equation}
\begin{gathered}
z_{m,3}=-\frac13\mathcal T[\cN],\\
\begin{aligned}z_{m,2}={}&-\mfr_m^2+\frac13\mathcal T[\gfr]-\frac13\det\cN\\&+\frac1{12}\det w+\frac43(\epsilon\bm v)\cdot\afr^{(1)},\end{aligned}
\end{gathered}
\label{eq:M-z32}
\end{equation}
\begin{equation}
\begin{split}
z_{m,1}={}&\mfr_m\bfr_m-\frac83\langle\sM\sS\sM\rangle_m-\frac13\rho_m+\frac23\cD(\gfr,\cN)\\
&-\frac16\mathcal T[K]-\frac43(\epsilon\bm v)\cdot\big(\afr+\afr^{(2)}\big)+\frac1{12}\nu_m .
\end{split}
\label{eq:M-z1}
\end{equation}

\textbf{\emph{Uniqueness of $\chi_m$.}} The integrand $\mathcal Y$ of equation~\eqref{eq:M-Y}, before the $\zeta$ integral, also has poles only at the band energies, and its partial fractions give a second band decomposition. The two agree after the momentum integral, band by band. By equation~\eqref{eq:M-YXZ}, $\mathcal Y=\partial_a\mathcal X_a+\frac1{12}\partial_E\mathcal Z$, where $\mathcal X_a$ is also a trace of resolvents with poles only at the band energies. The derivatives $\partial_a$ and $\partial_E$ of the principal part at $\lambda_m$ still have poles only at $\lambda_m$, so by the uniqueness of partial fractions the part of $\mathcal Y$ of band $m$ is $\partial_a$ of the part of $\mathcal X_a$ of band $m$ plus $\frac1{12}\partial_E$ of the part of $\mathcal Z$ of band $m$. The first is the momentum derivative of a periodic function, since its coefficients are traces of $\sP_m$, powers of $\sS$ and derivatives of $\sH$, and integrates to zero; the second gives equation~\eqref{eq:M-chimG} after the $\zeta$ integral. The integrated $\chi_m$ is therefore the same in both decompositions, at each Matsubara frequency, as long as band $m$ is isolated. Its integrand is not unique: integrations by parts within a band move terms between the weights.

\textbf{\emph{Fermi surface and Fermi sea.}} We use this freedom to bring the static $\chi_m$, equation~\eqref{eq:chimz}, to the form of equation~\eqref{eq:chim}. Each step uses, for a periodic vector field $\bm\zeta$ and a function $F$,
\begin{equation}
\int_{\bm p}(\nabla\cdot\bm\zeta)\,F(\lambda_m)=-\int_{\bm p}(\bm\zeta\cdot\bm v)\,F'(\lambda_m),
\label{eq:M-ibp}
\end{equation}
since $\partial_aF(\lambda_m)=v_aF'(\lambda_m)$.

(i) The $f''$ term. By equation~\eqref{eq:M-z32}, $\frac12z_{m,3}=-\frac16\mathcal T[\cN]=-\frac16\epsilon_{ab}\epsilon_{cd}\cN_{ac}v_bv_d$, and $v_bf''=\partial_bf'$. Integrating by parts in $\partial_b$,
\begin{equation}
\begin{split}
\frac12\int_{\bm p}z_{m,3}f''&=\frac16\int_{\bm p}\epsilon_{ab}\epsilon_{cd}\,\partial_b\big(\cN_{ac}v_d\big)f'\\
&=\frac16\int_{\bm p}\big[\bm v\cdot(\nabla\cdot\adj\cN)+2\cD(\cN,\imass)\big]f',
\end{split}
\label{eq:M-stepi}
\end{equation}
where $\partial_bv_d=\imass_{bd}$ and $\epsilon_{ab}\epsilon_{cd}\partial_b\cN_{ac}=(\nabla\cdot\adj\cN)_d$.

(ii) The $f'$ terms. By equations~\eqref{eq:M-z32} and \eqref{eq:M-stepi}, the coefficient of $f'$ becomes
\begin{equation}
\begin{gathered}
\begin{aligned}&z_{m,2}+\frac16\big[\bm v\cdot(\nabla\cdot\adj\cN)+2\cD(\cN,\imass)\big]\\
&\quad=-\mfr_m^2+\frac1{12}\det\imass+\bm v\cdot\bm\eta,\end{aligned}\\
\bm\eta=\frac13\adj\gfr\,\bm v+\frac43\epsilon^T\afr^{(1)}+\frac16\nabla\cdot\adj\cN .
\end{gathered}
\label{eq:M-eta}
\end{equation}
The determinants combine into the Landau--Peierls term, $\frac1{12}\det w-\frac13\det\cN+\frac13\cD(\cN,\imass)=\frac1{12}\det\imass$ for $\imass=w+2\cN$, and the velocity terms, with $\mathcal T[\gfr]=\bm v\cdot\adj\gfr\,\bm v$ and $(\epsilon\bm v)\cdot\afr^{(1)}=\bm v\cdot\epsilon^T\afr^{(1)}$, form $\bm v\cdot\bm\eta$. By equation~\eqref{eq:M-ibp}, $\int_{\bm p}(\bm v\cdot\bm\eta)f'=-\int_{\bm p}(\nabla\cdot\bm\eta)f$, which moves this term into the Fermi sea. Equation~\eqref{eq:chimz} then becomes equation~\eqref{eq:chim}.

\textbf{\emph{Rewriting the Fermi-sea coefficient.}} For the interpretation in Results D we rewrite $z_{m,1}-\nabla\cdot\bm\eta$, which contains brackets without a simple meaning, $\rho_m$, $\nu_m$ and $\afr^{(2)}$. We split $\bm\eta=\bm\xi+\cP_m$ with
\begin{equation}
\begin{gathered}
\bm\xi=-\frac16\adj\gfr\,\bm v+\frac13\epsilon^T\afr^{(1)}-\frac1{12}\nabla\cdot\adj\cN,\\
\cP_m=\frac12\adj\gfr\,\bm v+\epsilon^T\afr^{(1)}+\frac14\nabla\cdot\adj\cN,
\end{gathered}
\label{eq:M-xiP}
\end{equation}
where the coefficients of $\bm\xi$ are fixed by requiring that $z_{m,1}-\nabla\cdot\bm\xi$ contain no $\rho_m$, no $\nu_m$ and no $\bm v\cdot(\nabla\cdot\adj\gfr)$. Identities for the momentum derivatives of the band quantities (Supplementary Note 4) then give, pointwise, $z_{m,1}-\nabla\cdot\bm\xi=-C_m$ with
\begin{equation}
C_m=2\sum_{l\neq m}\frac{\tr\big[\tilde\sM^{lm\dagger}\tilde\sM^{lm}\big]}{\lambda_m-\lambda_l}-\frac32\mfr_m\bfr_m-\frac12\cD(\imass,\gfr)+\frac14\ell_m ,
\label{eq:Cm}
\end{equation}
where we used $\langle\tilde\sM^\dagger\sS\tilde\sM\rangle_m=\langle\sM\sS\sM\rangle_m+(\epsilon\bm v)\cdot\afr+\frac18\mathcal T[K]$. Hence $z_{m,1}-\nabla\cdot\bm\eta=-C_m-\nabla\cdot\cP_m$ pointwise.

\subsection*{8. Second-order energy}

Here we obtain $\cE^{(2)}_m$ by comparing the second-order term of the fluid, equation~\eqref{eq:M-Xi2}, with $\chi_m$ of Methods~7. For band $m$, equation~\eqref{eq:chim} gives
\begin{equation}
\Xi_2=\int_{\bm k}\Big\{\Big[\frac12\mfr_m^2-\frac1{24}\det\imass\Big]f'-\frac12\big(z_{m,1}-\nabla\cdot\bm\eta\big)f\Big\},
\label{eq:M-Xi2static}
\end{equation}
with $f$ and $f'$ at $\lambda_m$. Since $\nabla\times\bm s_m=\nabla\cdot(\epsilon\bm s_m)$ and $F_T'=f$, equation~\eqref{eq:M-ibp} gives $\int_{\bm k}(\nabla\times\bm s_m)F_T=\int_{\bm k}\bm s_m\cdot(\epsilon\bm v)f$; with this, $-2q^2\Xi_2$ of equation~\eqref{eq:M-Xi2} is equation~\eqref{eq:chifluid}. The $f'$ terms of equations~\eqref{eq:M-Xi2static} and \eqref{eq:M-Xi2} then agree identically: they are the Curie term, from the square of the first-order energy, and the Landau--Peierls term of equation~\eqref{eq:M-WK}. The $f$ terms agree for all $\mu$ and $T$ if
\begin{equation}
\cE^{(2)}_m=\mfr_m\bfr_m-\bm s_m\cdot(\epsilon\bm v)-\frac12\big(z_{m,1}-\nabla\cdot\bm\eta\big),
\label{eq:M-E2match}
\end{equation}
a local function of gauge-invariant band quantities. With $z_{m,1}-\nabla\cdot\bm\eta=-C_m-\nabla\cdot\cP_m$ (Methods~7), it is equation~\eqref{eq:E2}. The comparison determines $\cE^{(2)}_m$ only up to terms $(\epsilon\bm v)\cdot\nabla\phi$ with a periodic $\phi$, which leave every phase-space integral unchanged; such terms correspond to another choice of the covariant momentum, related to $\bm k$ by an area-preserving map.

\subsection*{9. Lieb-lattice model}

\begin{figure}
\centering
\includegraphics[width=\linewidth]{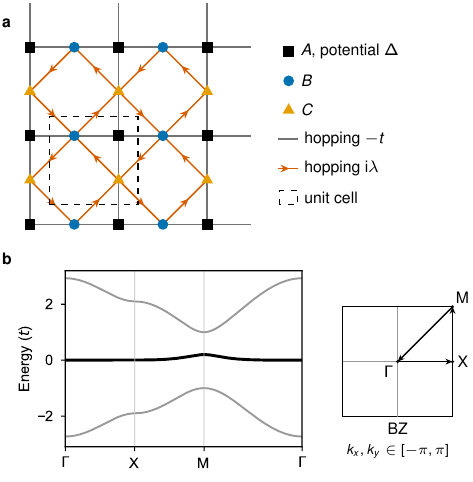}
\caption{\textbf{Lieb-lattice model.} \textbf{a}, Lattice with the orbitals $A$, $B$ and $C$, the nearest-neighbor hopping $-t$, the potential $\Delta$ on $A$, and the hopping between $B$ and $C$ with amplitude $\iu\lambda$ along the arrows, counterclockwise around each empty plaquette; dashed: unit cell. \textbf{b}, Bands along $\Gamma$--X--M--$\Gamma$ for $\lambda=0.25t$ and $\Delta=0.2t$, with the path in the Brillouin zone (right); the middle band (black) has Chern number zero.}
\label{fig:liebmodel}
\end{figure}

The model of Fig.~\ref{fig:lieb}, shown in Fig.~\ref{fig:liebmodel}, has three orbitals per unit cell on a square lattice with lattice constant $a=1$: $A$ at the corner, $B$ at $\frac12\bm a_1$ and $C$ at $\frac12\bm a_2$. With the nearest-neighbor hopping $-t$, a potential $\Delta$ on $A$, and an imaginary hopping between $B$ and $C$ of amplitude $\lambda$, which breaks time reversal, the symbol in the convention of Methods~1 is
\begin{equation}
\setlength{\arraycolsep}{1.2pt}
\sH(\bm p)=\begin{pmatrix}\Delta & -2t\cos\frac{p_x}2 & -2t\cos\frac{p_y}2\\ -2t\cos\frac{p_x}2&0&4\iu\lambda\sin\frac{p_x}2\sin\frac{p_y}2\\ -2t\cos\frac{p_y}2&-4\iu\lambda\sin\frac{p_x}2\sin\frac{p_y}2&0\end{pmatrix}.
\label{eq:M-lieb}
\end{equation}
The term $\lambda$ may be part of a static self-energy; here it is a parameter. At $M=(\pi,\pi)$ the levels are $\Delta$ and $\pm4\lambda$. For $\Delta=0$ the middle band is exactly flat. For $\lambda=0.25t$ and $\Delta=0.2t$, the bands are separated by gaps of $1.2t$ and $0.8t$, the middle band lies between $0$ and $0.2t$, and the Chern numbers are $-1$, $0$ and $1$ from bottom to top. The band quantities of Methods~5 are computed from the band projectors on a $160\times160$ grid, with momentum derivatives taken spectrally.

\begin{acknowledgments}
{I thank Leon Balents, Andrey Chubukov and J\"orn Venderbos for helpful discussions related to this work. I also thank Yuxuan Wang and Ethan Huecker for collaborations on related problems and for many useful discussions.} 

\emph{Use of AI tools}: This work was carried out interactively with Claude Opus 5.5 (Anthropic), through the Claude Code interface and directed by the author's prompts. It carried out symbolic calculations and literature searches, drafted the manuscript, and wrote the code for the figures and for the numerical checks at finite flux. GPT-6 Astra and Sol (OpenAI) were used to cross-check calculations and the literature. All calculations, derivations, code and references were independently checked by the author, who takes full responsibility for the content.

\end{acknowledgments}

\bibliography{P2_refs}

\end{document}